\documentclass{SciPost}

\hypersetup{
    colorlinks,
    linkcolor={red!50!black},
    citecolor={blue!50!black},
    urlcolor={blue!80!black}
}

\usepackage[bitstream-charter]{mathdesign}
\usepackage{graphicx}
\usepackage{booktabs,array}
\usepackage{float}

\usepackage{hyperref}
\usepackage{multirow}
\usepackage{hhline}   

\usepackage{xcolor}
\definecolor{darkgreen}{rgb}{0.0,0.39,0.0} 

\usepackage{booktabs}
\usepackage{array}
\usepackage{makecell}
\usepackage{graphicx} 
\usepackage{caption}

\renewcommand{\arraystretch}{0.92}

\fancypagestyle{SPstyle}{
\fancyhf{}
\lhead{\colorbox{scipostblue}{\bf \color{white} ~SciPost Physics Community Reports }}
\rhead{{\bf \color{scipostdeepblue} ~Submission }}

\fancyfoot[C]{\textbf{\thepage}}
}

\begin{document}
\pagestyle{SPstyle}

\begin{center}{\Large \textbf{\color{scipostdeepblue}{
Pseudoscalar Higgs boson rapidity distributions \\[0.5ex] in gluon-gluon fusion:  next-to-soft virtual resummation \\[0.5ex] with modern PDFs
}}}\end{center}

\begin{center}\textbf{
Maria Vittoria Garzelli\textsuperscript{1$\star$},
Sven-Olaf Moch\textsuperscript{1$\dagger$},
Surabhi Tiwari\textsuperscript{2$\ddag$}}\\
\end{center}

\begin{center}
{\bf 1} II. Institut f\"ur Theoretische Physik, Universit\"at Hamburg, \\ Luruper Chaussee 149, D-22761 Hamburg, Germany\\
{\bf 2} Instituto de F\'{\i}sica Corpuscular, Universitat de Val\`{e}ncia - Consejo Superior de Investigaciones Cient\'{\i}ficas, Parc Cient\'{\i}fic, E-46980 Paterna, Valencia, Spain\\
\vspace{0.2cm}
e-mail:
${}^{\star}${\small \sf maria.vittoria.garzelli@desy.de},$\,$
${}^{\dagger}${\small \sf sven-olaf.moch@desy.de},$\,$
${}^{\ddag}${\small \sf surabhi.tiwari@ific.uv.es}
\end{center}

\section*{\color{scipostdeepblue}{Abstract}}
         {
We present predictions for the rapidity distribution of a pseudoscalar Higgs boson produced via gluon–gluon fusion at the Large Hadron Collider (LHC). The calculation employs next-to-soft-virtual resummation at next-to-next-to-leading logarithmic accuracy ($\overline{\mathrm{NNLL}}$) for the rapidity spectrum matched to approximate fixed-order perturbation theory at next-to-next-to-leading order (NNLO$_A$) in QCD. 
Using modern parton distribution functions (PDFs), we provide predictions at
$\sqrt{s}$ = 13, 13.6 and 14 ~TeV (Run 2, Run 3 and Run 4, respectively), and
assess PDF-induced uncertainty spread across ra\-pi\-di\-ty bins.
The resummed predictions exhibit an enhancement relative to the NNLO fixed-order results \textcolor{black}{in all rapidity bins, especially in the forward region. The
choice of PDF set leads to additional variations, which also become most pronounced
in the forward rapidity region.} Our results quantify the interplay between higher-order QCD corrections from resummation and PDF uncertainties in the rapidity distribution of pseudoscalar Higgs bosons at the LHC.
}

\vspace{\baselineskip}


\vspace{10pt}
\noindent\rule{\textwidth}{1pt}
\tableofcontents
\noindent\rule{\textwidth}{1pt}
\vspace{10pt}

\section{Introduction}
The exploration of Higgs boson properties remains at the core of the LHC Physics program, offering precision tests of the Standard Model (SM) and avenues for uncovering New Physics. In many beyond-SM (BSM) scenarios, particularly in supersymmetric frameworks like the Minimal Supersymmetric SM (MSSM), the Higgs sector extends to include a CP-odd (pseudoscalar) Higgs boson, beyond charged Higgs boson states. Accurate theoretical predictions for pseudoscalar Higgs boson production, especially via gluon–gluon fusion, are essential for separating new physics signatures from the scalar Higgs boson of the SM and for constraining model parameters such as \(\tan\beta\) \cite{Ref:MSSM_Higgs}, where $\tan \beta$ is the ratio of vacuum expectation values $v_i$, $i=1,2$ in the extended Higgs sector.

In perturbative QCD, these predictions receive significant contributions near the partonic threshold, where soft-gluon emissions introduce large logarithmic corrections that spoil fixed-order convergence. To remedy this, one must perform all-order resummation of such logarithms. Recently, subleading logarithms called next-to-soft–virtual terms have garnered attention for their sizable phenomenological effects. In a recent work~\cite{Arxiv2309_14833}, one of us investigated the rapidity distribution of the CP-odd Higgs boson produced via gluon-gluon fusion, including soft-virtual (SV) and next-to-SV (NSV) contributions resummed to next-to-next-to-leading logarithmic ($\mathrm{\overline{NNLL}}$) accuracy, matched to the approximate fixed-order predictions at approximate next-to-next-to-leading order (NNLO$_A$). That study demonstrated that resummation effects lead to a significant enhancement of the rapidity distribution and improved perturbative stability, establishing a robust framework for precision phenomenology of pseudoscalar Higgs boson production. However, a crucial component of such studies is also the interplay between perturbative QCD corrections and the nonperturbative component, parton distribution functions (PDFs). While higher-order QCD corrections and the resummation of logarithmically enhanced contributions are essential to reduce renormalization scale uncertainties, the theoretical precision is ultimately limited by the uncertainties of the PDFs, which reflect the methodology and datasets employed in their global fits~\cite{Sterman:1987,Catani:1989ne,Becher:2006nr}.

The present work extends this analysis by systematically incorporating multiple modern PDF sets~\cite{ABMP16,CT18,MSHT20,MMHT2014,NNPDF40,MSHT20aN3LO,NNPDF40aN3LO}, accurate to NNLO and approximate next-to-next-to-next-to-leading order (N3LO) in QCD. 
Since different global analyses rely on distinct experimental inputs, theoretical assumptions, and statistical methodologies, their predictions can vary noticeably. By evaluating the resummed rapidity distribution with a variety of PDF sets, we provide a quantitative assessment of the PDF-induced uncertainties and examine their phenomenological impact on the 
resummed predictions. This allows for a clearer separation of perturbative and nonperturbative sources of uncertainty, offering an improved baseline for precision studies of pseudoscalar Higgs production at the LHC.

\section{Pseudoscalar Higgs boson in the effective theory}

In the heavy top--quark effective field theory, the interaction of the CP--odd Higgs field with QCD is described by the effective Lagrangian
\begin{equation}
\mathcal{L}^{A}_{\text{eff}}
= \chi_A(x)\Bigg[-\frac{1}{8}\,C_G\,\mathcal{O}_G(x)\;-\;\frac{1}{2}\,C_J\,\mathcal{O}_J(x)\Bigg],
\label{eq:lag}
\end{equation}
where the relevant operators are
\begin{equation}
\mathcal{O}_G(x)=G^{a}_{\mu\nu}\,\tilde G^{a\,\mu\nu}\equiv \epsilon_{\mu\nu\rho\sigma}\,G^{a\,\mu\nu}G^{a\,\rho\sigma},\qquad
\mathcal{O}_J(x)=\partial_\mu\!\left(\bar\psi\,\gamma^\mu\gamma_5\,\psi\right).
\label{eq:ops}
\end{equation}
Here $G^a_{\mu\nu}$ is the gluon field strength tensor, $\tilde G^{a\,\mu\nu}$ its dual, and $\psi$ denotes quark fields. 

The Wilson coefficients $C_G$ and $C_J$ associated with the two operators arise from integrating out the heavy-quark loop within the framework of the effective theory. According to the Adler--Bardeen theorem~\cite{Adler:1969gk}, $C_G$ does not receive QCD corrections beyond one loop, while $C_J$ only begins to contribute at $\mathcal{O}(a_s^2)$ and receives higher-order corrections:
\begin{equation}
C_G \;=\; -\,a_s\,\sqrt{\tfrac{G_F}{2}}\;\cot\beta,\qquad
C_J \;=\;-\Bigg[\,a_s\,C_F\!\left(\tfrac{3}{2}-3\ln\tfrac{\mu_R^2}{m_t^2}\right)+a_s^2\,C_J^{(2)}+\cdots\Bigg]\,C_G,
\label{eq:wc}
\end{equation}
with the strong coupling $a_s=g_s^2/(16\pi^2)$, $G_F$ the Fermi constant, $m_t$ the top--quark mass, $C_F=4/3$ in QCD, $\mu_R$ the renormalization scale, and $\cot\beta$ the mixing angle in the Two-Higgs-Doublet model.
These conventions follow the earlier work~\cite{Arxiv2309_14833}.

At the hadron level, the rapidity distribution takes the factorised form
\begin{equation}
\frac{d\sigma^A}{dy}
= \sigma^{A,(0)}(\tau,m_A^2)
\sum_{a,b}\int_{x_1^0}^1\frac{dz_1}{z_1}\int_{x_2^0}^1\frac{dz_2}{z_2}\,
f_a\!\Big(\frac{x_1^0}{z_1},\mu_F^2\Big)\,
f_b\!\Big(\frac{x_2^0}{z_2},\mu_F^2\Big)\,
\Delta^A_{d,ab}(z_1,z_2,m_A^2;\mu_F^2,\mu_R^2).
\label{eq:rapidity}
\end{equation}
Here, $y$ denotes the rapidity of the pseudoscalar Higgs boson $A$. The indices $a,b$ label the incoming partons, $f_{a,b}$ denote their parton distribution functions (PDFs), and $\Delta^A_{d,ab}$ are the finite partonic coefficient functions. Furthermore, $\sigma^{A,(0)}$ is the Born cross section for pseudoscalar Higgs boson production, and $\tau=m_A^2/s$ is the hadronic scaling variable, with $s$ denoting the hadronic centre-of-mass energy.

The variables $z_1$ and $z_2$ are the partonic scaling variables associated with the two incoming partons. They are defined as $z_i=x_i^0/x_i$, where $x_i^0$ are the Born-level momentum fractions, 
\begin{equation}
x_1^0 = \sqrt{\tau}\,e^y,
\qquad
x_2^0 = \sqrt{\tau}\,e^{-y}, 
\label{eq:born_momentum_fractions}
\end{equation}
and $x_i$ are the actual momentum fractions of the incoming partons. The partonic threshold limit corresponds to $z_1,z_2\to 1$, where there is no energy available for additional radiation. For the inclusive cross section, the corresponding single scaling variable is conventionally denoted by $z$.

An important simplification at higher orders comes from the \emph{ratio method}, which has been applied to the inclusive cross section for pseudoscalar Higgs production in Ref.~\cite{Ahmed:2016otz} to relate it to the scalar Higgs beyond NLO. The difference between exact and approximate results appears only through next-to-next-to-soft terms, suppressed by $(1-z)^2$ relative to the leading soft contributions, and thus vanishing in the threshold limit $z \to 1$. Moreover, no $\log(1-z)$ terms arise in this difference at NNLO which implies that the pseudoscalar inclusive cross section can be obtained from the scalar one using the ratio method, accurate up to NSV terms. 
\textcolor{black}{Ref.~\cite{Ahmed:2016otz} further showed that the approximate NNLO results closely reproduce the exact prediction, with discrepancies of at most up to about $2$\textperthousand\ at high masses and $1\%$ at low masses of the pseudscalar Higgs boson $A$.} Motivated by these observations for the inclusive case at NNLO, we extend the method beyond NLO to improve the theoretical precision of pseudoscalar Higgs rapidity distributions, relating them to the scalar case through finite ratios of form factors,

\begin{align}\label{eq:AH}
 \frac{d\sigma^{A}}{dy} = {\cal R_{AH}} \times  \bigg( \frac{\sigma^{A,(0)}}{\sigma^{H,(0)}} \bigg) \times \frac{1}{C_H^2} \frac{d\sigma^{H}}{dy} \,,
\end{align}
with $\sigma^{H,(0)}$ being the Born cross section for scalar Higgs and $C_H$ the Wilson coefficient for $ggH$ effective vertex \cite{Chetyrkin:1997iv}. In the above formula, ${\cal R_{AH}}$ is the ratio of the modulus square of the finite form factors ($FF$) corresponding to pseudoscalar and scalar Higgs \cite{Anastasiou:2015vya, Ahmed:2015qpa}, that means ${\cal R_{AH}}=\frac{|FF_A|^2}{|FF_H|^2}$. The expression of the ratio factor ${\cal R_{AH}}$ up to $a_s^3$ is provided in Ref.~\cite{Arxiv2309_14833}.
This construction allows the pseudoscalar cross section at NLO and NNLO to be obtained directly from the scalar one, avoiding a full recalculation of pseudoscalar diagrams while preserving the threshold logarithmic structure. \\
The ratio of the Born cross sections in Eq.~\eqref{eq:AH} retains
the full top-quark mass dependence,
\begin{equation}
  \frac{\sigma^{A,(0)}}{\sigma^{H,(0)}}
  = \cot^2\!\beta \;
    \frac{\bigl|\tau_t f(\tau_t)\bigr|^2}
         {\bigl|\tau_t\left[1+(1-\tau_t)f(\tau_t)\right]\bigr|^2} ,
  \qquad \tau_t = \frac{4m_t^2}{m_A^2} ,
  \label{eq:bornratio}
\end{equation}
where the one-loop function ~\cite{Bhattacharya:2021hae} is
\begin{equation}
  f(\tau_t) =
  \begin{cases}
    \arcsin^2 \dfrac{1}{\sqrt{\tau_t}} , & \tau_t \ge 1 ,\\[2ex]
    -\dfrac{1}{4}\left[\ln\dfrac{1+\sqrt{1-\tau_t}}{1-\sqrt{1-\tau_t}} - i\pi\right]^2 ,
      & \tau_t < 1 .
  \end{cases}
  \label{eq:loopfunction}
\end{equation}
For $m_A > 2m_t$ the function $f$ develops an imaginary part, which corresponds to the
absorptive contribution of the $A \to t\bar t$ channel and has to be retained in the
modulus squared. In the heavy top-quark limit $\tau_t \to \infty$, i.e.\ $m_A \ll 2 m_t$,
the ratio reduces to the
familiar value $\tfrac{9}{4}\cot^2\!\beta$, whereas for $m_A = 345$~GeV it is
substantially larger, since $\tau_t \simeq 1$ lies at the $t\bar t$ threshold where
$|\tau_t f(\tau_t)|^2$ is maximal.

We note that the present calculation does not include non-relativistic $t\bar t$ dynamics near threshold, such as quasi-bound-state formation and the associated Coulomb-enhanced QCD corrections, nor does it account for interference with the pseudoscalar Higgs contribution.
While the full top-mass dependence is retained in the Born form factor, the higher-order corrections considered here concern soft-gluon radiation and do not resum these non-relativistic threshold effects. A dedicated treatment of the non-relativistic top-quark dynamics can be found, for example, in \cite{Garzelli:2026ctb}.

In the threshold region for the pseudoscalar Higgs boson, logarithmically enhanced contributions from soft and collinear radiation dominate. 
The resummed radiative factor takes the compact convolutive--exponential form as shown below,
\begin{equation}
\Delta^{A,\text{SV+NSV}}_{d,g}(q^2,\mu_R^2,\mu_F^2;z_1,z_2)
=\mathcal{C}\exp\!\Big(\Psi^A_{d,g}(q^2,\mu_R^2,\mu_F^2;z_1,z_2,\epsilon)\Big)\Big|_{\epsilon=0},
\label{eq:resum}
\end{equation}
where $\mathcal{C}$ denotes the convolution in momentum space ($z$--space). 
The explicit exponent is given by
\begin{align}
\Psi^{A}_{d,g}(q^2,\mu_R^2,\mu_F^2;z_1,z_2,\epsilon)
&=\Big(\ln (Z^{A}_g)^2+\ln\lvert \hat F^{A}_g\rvert^2\Big)\delta(z_1)\delta(z_2) \nonumber \\
&\quad+ \mathcal{C}\,\ln S^{A}_{d,g}(q^2,z_1,z_2,\epsilon) \nonumber \\
&\quad- \mathcal{C}\,\ln \Gamma_{gg}(z_1,\mu_F^2,\epsilon)\,\delta(z_2) \nonumber \\
&\quad- \mathcal{C}\,\ln \Gamma_{gg}(z_2,\mu_F^2,\epsilon)\,\delta(z_1),
\label{eq:psi}
\end{align}
where $Z_g^A$ is the operator renormalization constant, $\hat F^A_g$ the gluon form factor, $S^A_{d,g}$ the soft function, and $\Gamma_{gg}$ the mass--factorization kernels. 
Their interplay ensures finiteness for $\epsilon \to 0$ and generates the dominant SV and NSV structures in the partonic cross section.

In this project, we work in the matched NNLO$_A$+$\overline{\mathrm{NNLL}}$ framework where the approximate NNLO$_A$ fixed-order predictions obtained via the ratio method are combined with next-to-next-to-leading logarithmic resummation. 
This ensures the fixed order terms are retained while higher-order threshold logarithms are resummed to $\overline{\mathrm{NNLL}}$ accuracy.
With this set--up we extend the earlier analysis by incorporating several modern NNLO and approximate N3LO PDF sets to quantify their phenomenological impact on the pseudoscalar Higgs rapidity distribution at the LHC.

\section{Predictions}
We present numerical predictions for the rapidity distribution of a pseudoscalar Higgs boson produced via gluon-gluon fusion at $\sqrt{s}$ = 13, 13.6 and 14~$\mathrm{TeV}$ in the heavy top--quark effective theory. Approximate NNLO$_A$ predictions are obtained using the ratio method,
starting from scalar Higgs rapidity distributions generated with the \texttt{FEHiP} \cite{Anastasiou:2005qj} code. The SV and NSV logarithms are resummed in double Mellin space using a dedicated in-house Fortran code (see e.g.\ \cite{AH:2020qoa} for details),
and the resummed contributions are combined with the fixed-order results by subtracting overlapping terms in order to avoid double counting. Predictions based solely on SV logarithms are denoted by $\mathrm{N^n}\mathrm{LL}$, whereas those including SV+NSV logarithms are written as $\overline{\mathrm{N^n}\mathrm{LL}}$. The principal results in this work are presented at NNLO$_A$+$\overline{\mathrm{NNLL}}$ accuracy.

The numerical inputs used in this analysis follow the values recommended by the Particle Data Group (PDG) 2020\cite{ParticleDataGroup:2020ssz}\,\footnote{Changing the parameter values to the ones in the most recent PDG update~\cite{ParticleDataGroup:2026mpi} does not affect the main conclusions on the uncertainties quoted in this work.}. 
For the pseudoscalar Higgs boson mass we take $m_A = 345~\mathrm{GeV}$, which is in the ball-park of values motivated by recent experimental studies~\cite{CMS:2025kzt,ATLAS:2025mvr} observing a pseudoscalar excess at the top--quark pair--production threshold. Our cross section uncertainty studies are not very sensitive to the precise value of $m_A$.
For the top--quark mass we use $m_t = 172.5~\mathrm{GeV}$ in the on-shell renormalization scheme and all other electroweak parameters are chosen consistently. For our numerical analysis, the mixing parameter is fixed at $\cot\beta = 1$, and cross sections for other values of $\cot\beta$ can be obtained by a simple rescaling by $\cot^2\beta$. The two-loop constant $C_J^{(2)}$ appearing in (\ref{eq:wc}) is set to zero throughout because it is not yet available in the literature. 

Predictions are evaluated using a comprehensive selection of modern NNLO and approximate N$^3$LO PDF sets, all accessed through \texttt{LHAPDF} \cite{Buckley:2014ana}. 
 The list includes  \texttt{ABMP16\_5\_nnlo}~\cite{ABMP16}, \texttt{CT18NNLO}~\cite{CT18},  \texttt{MSHT20nnlo}~\cite{MSHT20}, \texttt{MMHT2014(68cl)}~\cite{MMHT2014}, and \texttt{NNPDF40\_nnlo}~\cite{NNPDF40} at NNLO, as well as \texttt{MSHT20an3lo}~\cite{MSHT20aN3LO} and \texttt{NNPDF40\_an3lo}~\cite{NNPDF40aN3LO} at approximate N$^3$LO. 
For each PDF set, we use the corresponding $\alpha_s(M_Z)$ value. For \texttt{ABMP16\_5\_nnlo} we use $m_t = 172.5$~GeV, as for all the other PDF sets. In
addition, for the runs at $\sqrt{s} = 13.6$~TeV, we also use $m_t = 170.05$~GeV, which is
the value extracted together with the PDFs and $\alpha_s(M_Z)$ in the ABMP16 fit itself. 

Unless otherwise stated, the choice $\mu_R = \mu_F = m_A$ for renormalization and factorization scales is made, and theoretical uncertainties are estimated by the standard canonical 7-point variation approach. Here, $\mu = \{ \mu_F, \mu_R \}$ is varied in the range $1/2 \leq \mu/m_A \leq 2$, keeping the ratio $\mu_R/\mu_F$ not larger than 2 and smaller than 1/2.

\begin{figure}[t!]
  \centering
  \includegraphics[width=\linewidth]{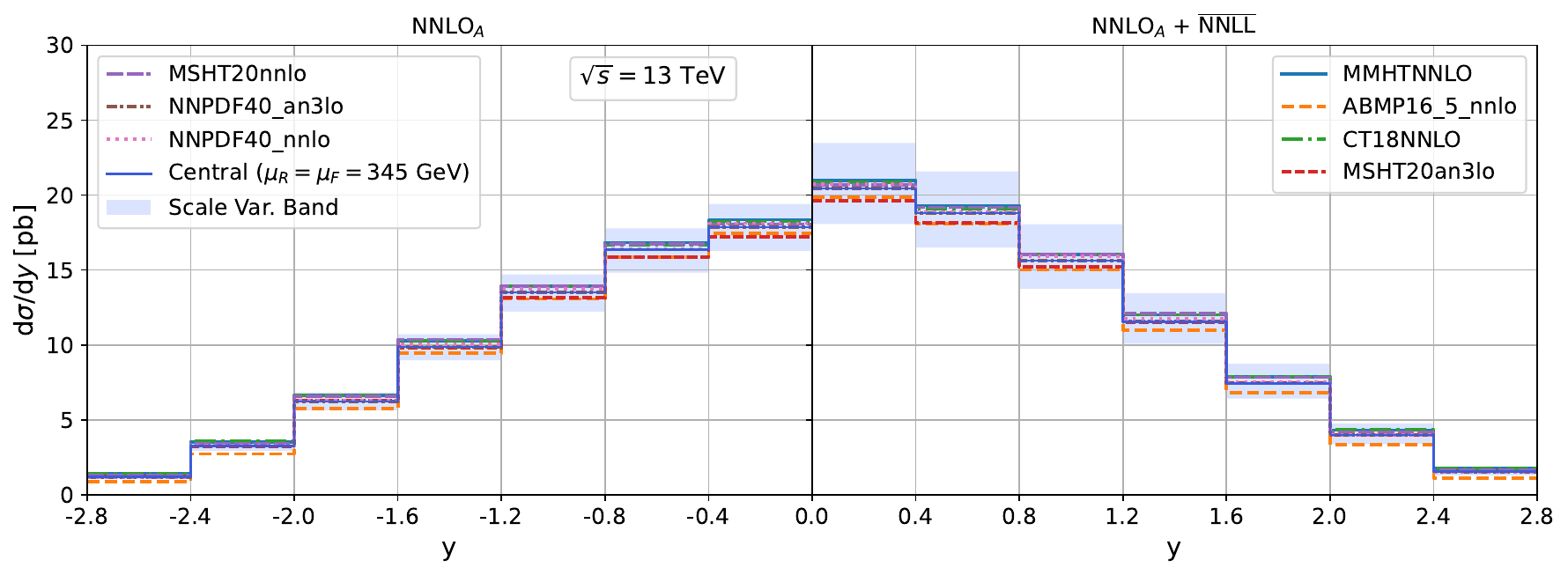}
  \includegraphics[width=\linewidth]{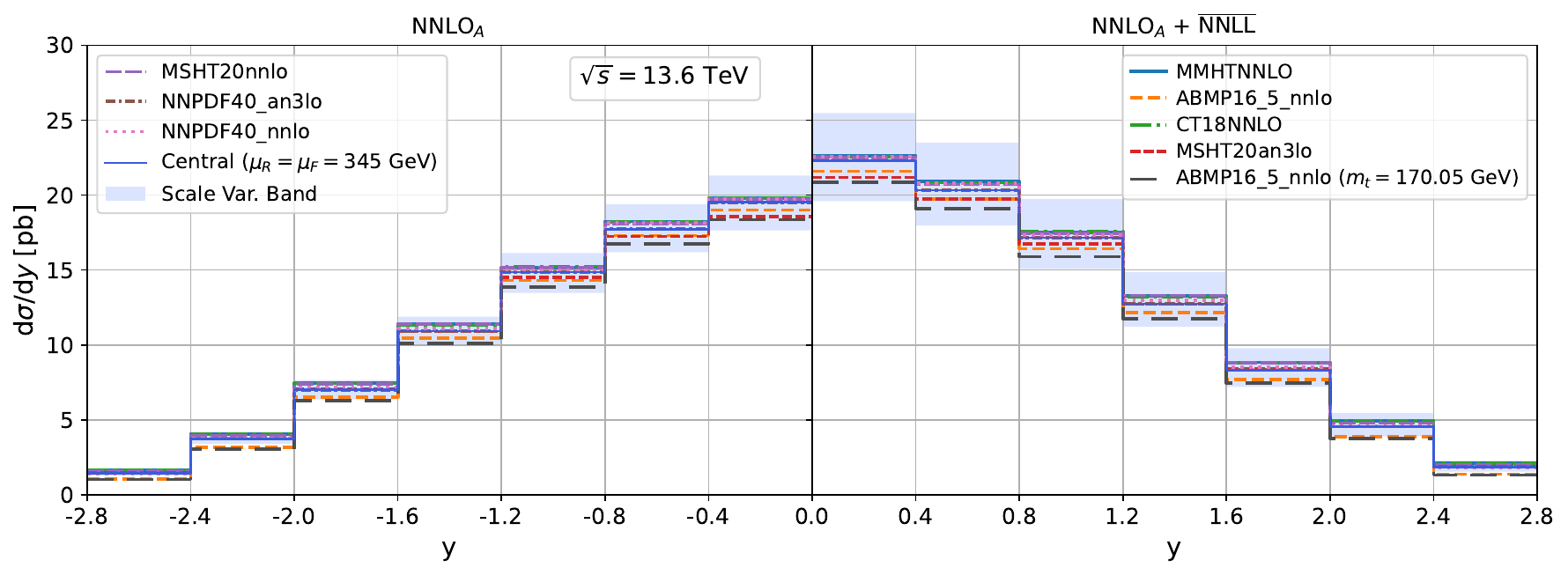}
  \includegraphics[width=\linewidth]{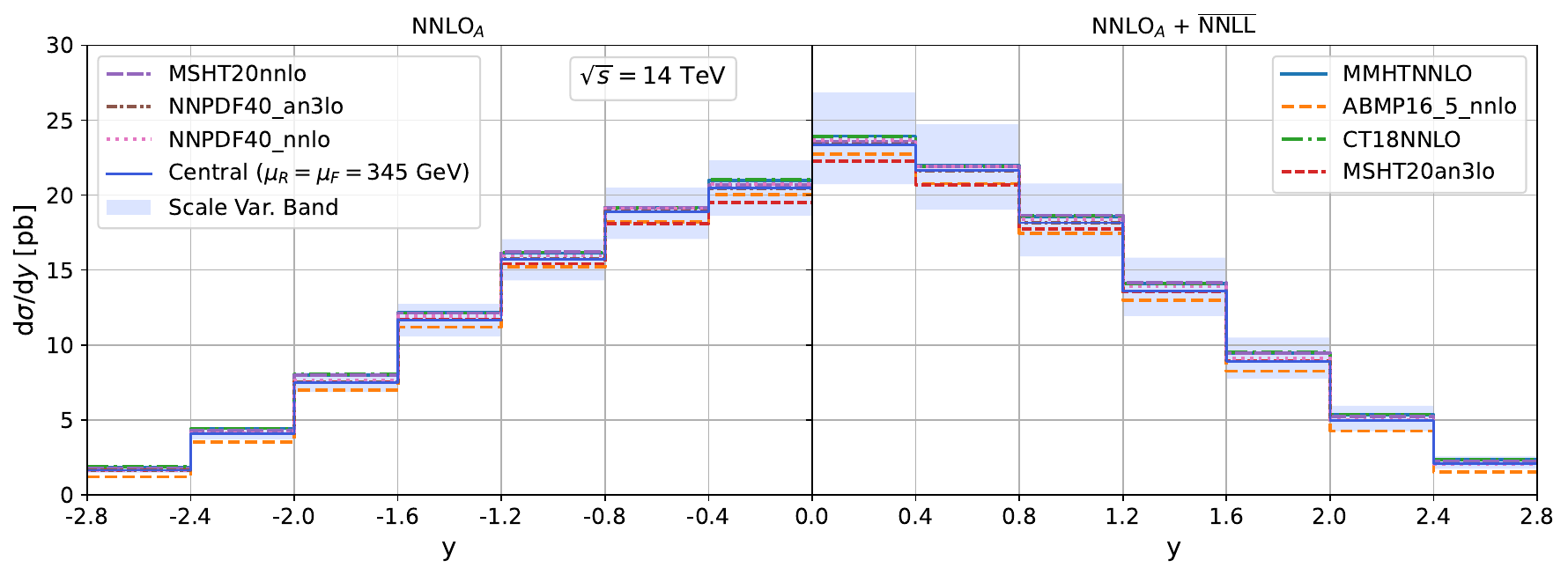}
  \caption{Bin-integrated rapidity distribution at NNLO$_A$ (left) and NNLO$_A$ + $\overline{\mathrm{NNLL}}$ (right).
  Lines denote predictions at central scale $\mu_R=\mu_F=345\,\mathrm{GeV}$ for the central PDF of each PDF set, whereas the band shows the 7-point scale variation for \texttt{NNPDF40\_an3lo}. The upper panel corresponds to $\sqrt{s}=$ 13 TeV, the middle one to $\sqrt{s}=$ 13.6 TeV, whereas the lower one to $\sqrt{s}=$ 14 TeV.
}
  \label{fig:fo-vs-foNSV}
\end{figure}

\begin{figure}[t!]
  \includegraphics[width=\linewidth]{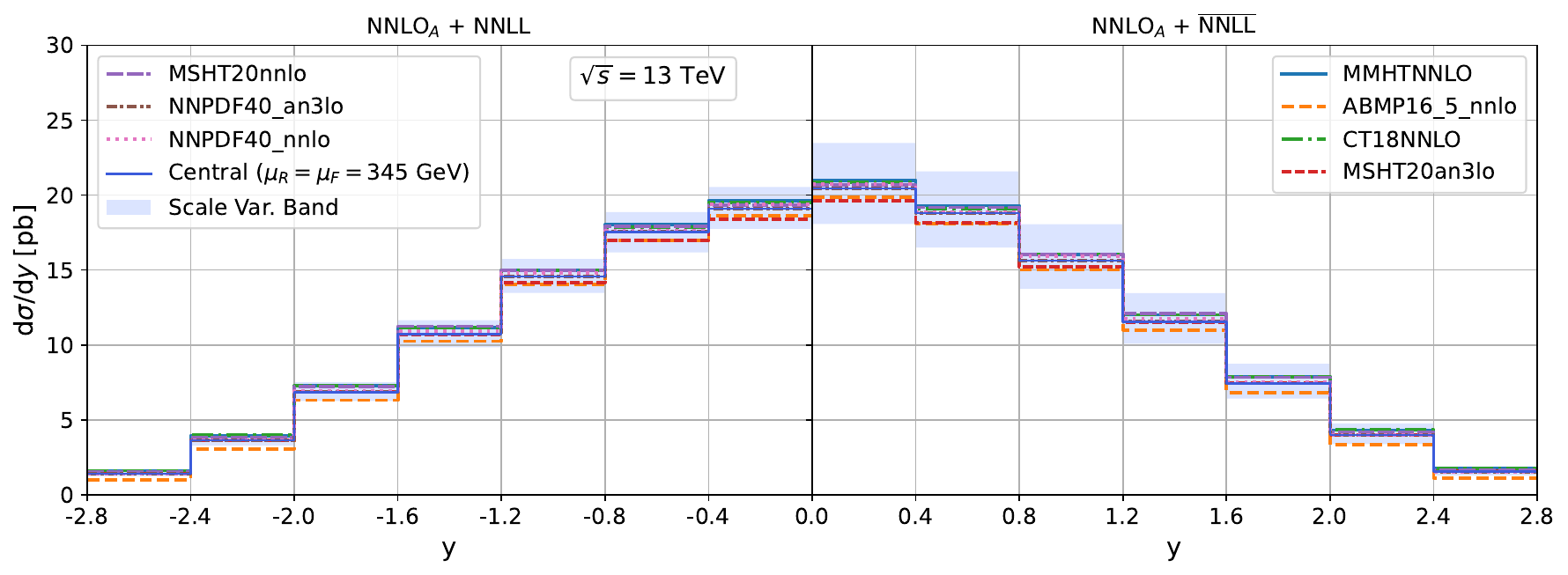}
  \includegraphics[width=\linewidth]{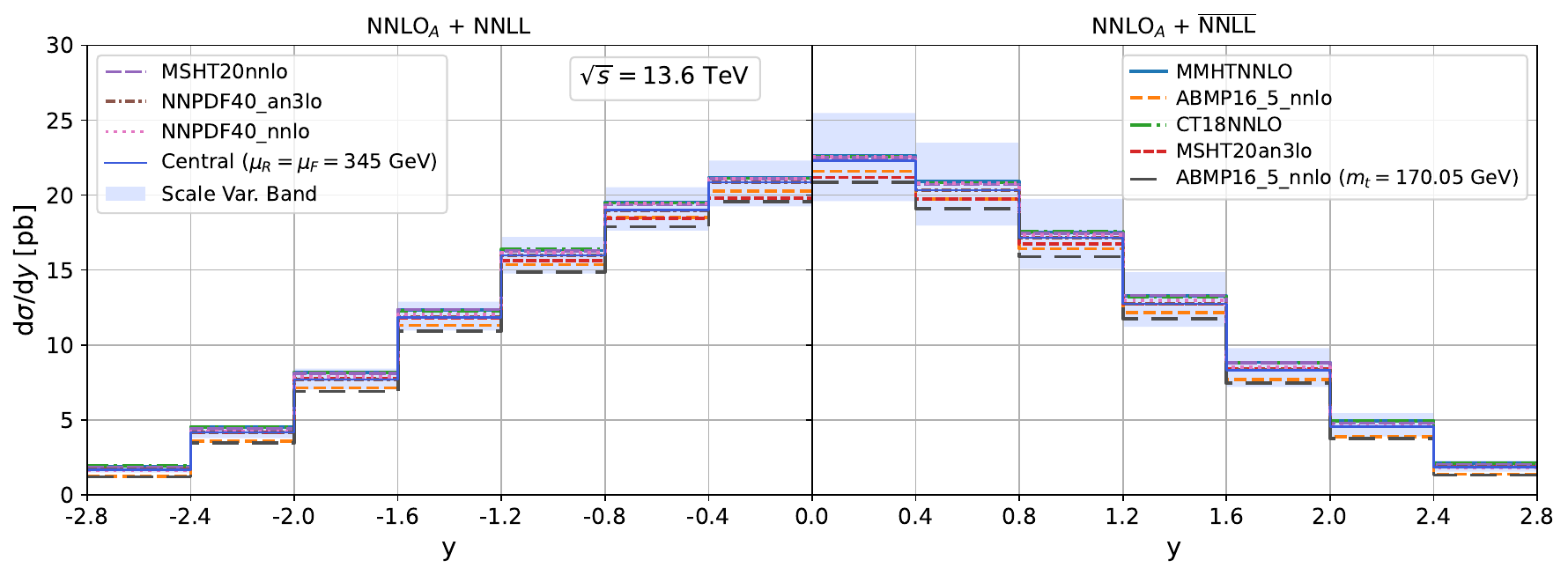}
  \includegraphics[width=\linewidth]{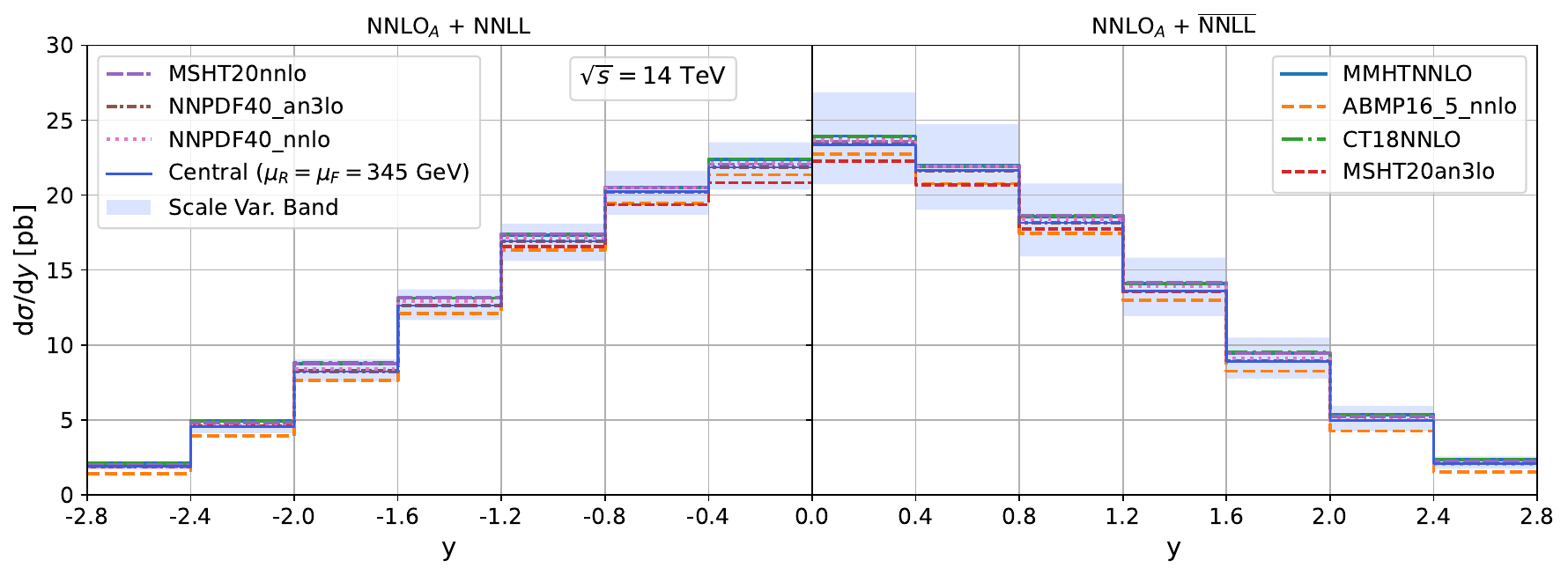}
  \caption{Bin-integrated rapidity distribution at NNLO$_A$ + NNLL (left) and NNLO$_A$ + $\overline{\mathrm{NNLL}}$ (right).    Lines denote predictions at central scale $\mu_R=\mu_F=345\,\mathrm{GeV}$ for each PDF set and the band shows 7-point scale variation for \texttt{NNPDF40\_an3lo}.
The upper panel corresponds to $\sqrt{s}=$ 13 TeV, the middle one to $\sqrt{s}=$ 13.6 TeV, whereas the lower one to $\sqrt{s}=$ 14 TeV.
  \label{fig:foSV-vs-foNSV}
}

\end{figure}

\begin{figure}[t!]
  \centering

  \begingroup
    \scriptsize
    \setlength{\tabcolsep}{2.2pt}
    \renewcommand{\arraystretch}{0.90}
\begingroup
\scriptsize
\setlength{\tabcolsep}{2.0pt}
\renewcommand{\arraystretch}{0.90}

\resizebox{\linewidth}{!}{%
\begin{tabular}{|l||r|r|r|r|r|r|r|}
\hline
\multirow{2}{*}{\textbf{PDF set}} & \multicolumn{7}{c|}{\textbf{NNLO}} \\
\hhline{|~||-------|}
 & $0.0$--$0.4$ & $0.4$--$0.8$ & $0.8$--$1.2$ & $1.2$--$1.6$ & $1.6$--$2.0$ & $2.0$--$2.4$ & $2.4$--$2.8$ \\ \hline
\texttt{MMHT2014(68cl)}~\cite{MMHT2014} & 18.36 & 16.83 & 13.90 & 10.29 & 6.63 & 3.54 & 1.39 \\ \hline
\texttt{ABMP16\_5\_nnlo}~\cite{ABMP16} & 17.45 & 15.86 & 13.06 & 9.44 & 5.74 & 2.72 & 0.86 \\ \hline
\texttt{CT18NNLO}~\cite{CT18} & 18.25 & 16.66 & 13.92 & 10.28 & 6.63 & 3.55 & 1.39 \\ \hline
\texttt{MSHT20an3lo}~\cite{MSHT20aN3LO} & 17.21 & 15.85 & 13.16 & 9.81 & 6.26 & 3.23 & 1.24 \\ \hline
\texttt{MSHT20nnlo}~\cite{MSHT20} & 18.07 & 16.73 & 13.91 & 10.36 & 6.58 & 3.42 & 1.31 \\ \hline
\texttt{NNPDF40\_nnlo}~\cite{NNPDF40} & 18.12 & 16.42 & 13.75 & 10.03 & 6.31 & 3.27 & 1.17 \\ \hline
\texttt{NNPDF40\_an3lo}~\cite{NNPDF40aN3LO} & $17.86^{+8.7\%}_{-8.8\%}$ & $16.36^{+8.7\%}_{-9.4\%}$ & $13.50^{+9.0\%}_{-9.4\%}$ & $9.86^{+8.6\%}_{-9.0\%}$ & $6.23^{+9.7\%}_{-9.4\%}$ & $3.25^{+9.6\%}_{-9.7\%}$ & $1.18^{+10.4\%}_{-10.3\%}$ \\ \hline
\end{tabular}}
\endgroup

    \vspace{0.5cm}
\begingroup
\scriptsize
\setlength{\tabcolsep}{2.0pt}
\renewcommand{\arraystretch}{0.90}

\resizebox{\linewidth}{!}{%
\begin{tabular}{|l||r|r|r|r|r|r|r|}
\hline
\multirow{2}{*}{\textbf{PDF set}} & \multicolumn{7}{c|}{\textbf{NNLO}} \\
\hhline{|~||-------|}
 & $0.0$--$0.4$ & $0.4$--$0.8$ & $0.8$--$1.2$ & $1.2$--$1.6$ & $1.6$--$2.0$ & $2.0$--$2.4$ & $2.4$--$2.8$ \\ \hline
\texttt{MMHT2014(68cl)}~\cite{MMHT2014} & 19.81 & 18.25 & 15.16 & 11.38 & 7.46 & 4.06 & 1.65 \\ \hline
\texttt{ABMP16\_5\_nnlo}~\cite{ABMP16} & 19.01 & 17.30 & 14.30 & 10.44 & 6.51 & 3.18 & 1.06 \\ \hline
\texttt{CT18NNLO}~\cite{CT18} & 19.78 & 18.20 & 15.25 & 11.34 & 7.44 & 4.04 & 1.66 \\ \hline
\texttt{MSHT20an3lo}~\cite{MSHT20aN3LO} & 18.57 & 17.25 & 14.53 & 10.90 & 7.06 & 3.72 & 1.48 \\ \hline
\texttt{MSHT20nnlo}~\cite{MSHT20} & 19.73 & 18.08 & 15.14 & 11.41 & 7.41 & 3.92 & 1.57 \\ \hline
\texttt{NNPDF40\_nnlo}~\cite{NNPDF40} & 19.73 & 18.14 & 14.98 & 11.08 & 7.16 & 3.77 & 1.41 \\ \hline
\texttt{NNPDF40\_an3lo}~\cite{NNPDF40aN3LO} & $19.52^{+9.1\%}_{-9.6\%}$ & $17.72^{+9.4\%}_{-8.6\%}$ & $14.85^{+8.7\%}_{-9.3\%}$ & $10.92^{+9.0\%}_{-9.1\%}$ & $7.00^{+9.2\%}_{-9.2\%}$ & $3.73^{+8.9\%}_{-9.0\%}$ & $1.44^{+9.0\%}_{-10.2\%}$ \\ \hline
\end{tabular}}
\endgroup

    \vspace{0.5cm}
\begingroup
\scriptsize
\setlength{\tabcolsep}{2.0pt}
\renewcommand{\arraystretch}{0.90}

\resizebox{\linewidth}{!}{%
\begin{tabular}{|l||r|r|r|r|r|r|r|}
\hline
\multirow{2}{*}{\textbf{PDF set}} & \multicolumn{7}{c|}{\textbf{NNLO}} \\
\hhline{|~||-------|}
 & $0.0$--$0.4$ & $0.4$--$0.8$ & $0.8$--$1.2$ & $1.2$--$1.6$ & $1.6$--$2.0$ & $2.0$--$2.4$ & $2.4$--$2.8$ \\ \hline
\texttt{MMHT2014(68cl)}~\cite{MMHT2014} & 20.98 & 19.18 & 16.13 & 12.14 & 7.97 & 4.43 & 1.84 \\ \hline
\texttt{ABMP16\_5\_nnlo}~\cite{ABMP16} & 20.04 & 18.23 & 15.21 & 11.19 & 6.99 & 3.50 & 1.20 \\ \hline
\texttt{CT18NNLO}~\cite{CT18} & 21.01 & 19.15 & 16.19 & 12.13 & 8.04 & 4.43 & 1.86 \\ \hline
\texttt{MSHT20an3lo}~\cite{MSHT20aN3LO} & 19.52 & 18.11 & 15.42 & 11.67 & 7.54 & 4.07 & 1.65 \\ \hline
\texttt{MSHT20nnlo}~\cite{MSHT20} & 20.67 & 19.15 & 16.22 & 12.14 & 8.00 & 4.30 & 1.75 \\ \hline
\texttt{NNPDF40\_nnlo}~\cite{NNPDF40} & 20.74 & 19.12 & 15.95 & 11.91 & 7.66 & 4.09 & 1.60 \\ \hline
\texttt{NNPDF40\_an3lo}~\cite{NNPDF40aN3LO} & $20.46^{+9.1\%}_{-8.9\%}$ & $18.90^{+8.5\%}_{-9.6\%}$ & $15.73^{+8.4\%}_{-9.1\%}$ & $11.65^{+9.3\%}_{-9.3\%}$ & $7.50^{+9.0\%}_{-8.4\%}$ & $4.07^{+9.5\%}_{-9.3\%}$ & $1.63^{+9.5\%}_{-10.6\%}$ \\ \hline
\end{tabular}}
\endgroup

  \endgroup

  \captionof{table}{Bin-integrated rapidity values $d\sigma/dy$ in pb at NNLO$_A$ for a pseudoscalar Higgs boson of mass $m_A = 345$~GeV. 
The upper table refers to $\sqrt{s}=$ 13 TeV, the middle one to $\sqrt{s}=$ 13.6 TeV, whereas the lower one to $\sqrt{s}=$ 14 TeV.
}
  \label{tab:bins-nnlo}

\end{figure}

\begin{figure}[t!]
\begingroup
    \scriptsize
    \setlength{\tabcolsep}{2.2pt}
    \renewcommand{\arraystretch}{0.90}
\begingroup
\scriptsize
\setlength{\tabcolsep}{2.0pt}
\renewcommand{\arraystretch}{0.90}

\resizebox{\linewidth}{!}{%
\begin{tabular}{|l||r|r|r|r|r|r|r|}
\hline
\multirow{2}{*}{\textbf{PDF set}} & \multicolumn{7}{c|}{\textbf{NNLO + NNLL}} \\
\hhline{|~||-------|}
 & $0.0$--$0.4$ & $0.4$--$0.8$ & $0.8$--$1.2$ & $1.2$--$1.6$ & $1.6$--$2.0$ & $2.0$--$2.4$ & $2.4$--$2.8$ \\ \hline
\texttt{MMHT2014(68cl)}~\cite{MMHT2014} & 19.63 & 18.03 & 14.97 & 11.16 & 7.28 & 3.95 & 1.61 \\ \hline
\texttt{ABMP16\_5\_nnlo}~\cite{ABMP16} & 18.63 & 16.97 & 14.04 & 10.25 & 6.31 & 3.07 & 1.01 \\ \hline
\texttt{CT18NNLO}~\cite{CT18} & 19.50 & 17.85 & 14.98 & 11.16 & 7.28 & 3.97 & 1.61 \\ \hline
\texttt{MSHT20an3lo}~\cite{MSHT20aN3LO} & 18.38 & 16.97 & 14.17 & 10.65 & 6.90 & 3.64 & 1.43 \\ \hline
\texttt{MSHT20nnlo}~\cite{MSHT20} & 19.32 & 17.92 & 14.97 & 11.24 & 7.24 & 3.83 & 1.52 \\ \hline
\texttt{NNPDF40\_nnlo}~\cite{NNPDF40} & 19.40 & 17.63 & 14.82 & 10.91 & 6.94 & 3.67 & 1.37 \\ \hline
\texttt{NNPDF40\_an3lo}~\cite{NNPDF40aN3LO} & $19.11^{+7.5\%}_{-7.1\%}$ & $17.55^{+7.5\%}_{-7.8\%}$ & $14.56^{+8.1\%}_{-7.5\%}$ & $10.72^{+8.7\%}_{-8.2\%}$ & $6.85^{+9.7\%}_{-8.7\%}$ & $3.65^{+11.1\%}_{-10.3\%}$ & $1.39^{+14.2\%}_{-11.1\%}$ \\ \hline
\end{tabular}}
\endgroup

    \vspace{0.5cm}
\begingroup
\scriptsize
\setlength{\tabcolsep}{2.0pt}
\renewcommand{\arraystretch}{0.90}

\resizebox{\linewidth}{!}{%
\begin{tabular}{|l||r|r|r|r|r|r|r|}
\hline
\multirow{2}{*}{\textbf{PDF set}} & \multicolumn{7}{c|}{\textbf{NNLO + NNLL}} \\
\hhline{|~||-------|}
 & $0.0$--$0.4$ & $0.4$--$0.8$ & $0.8$--$1.2$ & $1.2$--$1.6$ & $1.6$--$2.0$ & $2.0$--$2.4$ & $2.4$--$2.8$ \\ \hline
\texttt{MMHT2014(68cl)}~\cite{MMHT2014} & 21.17 & 19.53 & 16.31 & 12.33 & 8.17 & 4.52 & 1.90 \\ \hline
\texttt{ABMP16\_5\_nnlo}~\cite{ABMP16} & 20.27 & 18.49 & 15.35 & 11.31 & 7.14 & 3.56 & 1.24 \\ \hline
\texttt{CT18NNLO}~\cite{CT18} & 21.12 & 19.47 & 16.39 & 12.29 & 8.15 & 4.50 & 1.91 \\ \hline
\texttt{MSHT20an3lo}~\cite{MSHT20aN3LO} & 19.82 & 18.44 & 15.61 & 11.81 & 7.75 & 4.17 & 1.71 \\ \hline
\texttt{MSHT20nnlo}~\cite{MSHT20} & 21.07 & 19.36 & 16.28 & 12.36 & 8.12 & 4.39 & 1.80 \\ \hline
\texttt{NNPDF40\_nnlo}~\cite{NNPDF40} & 21.09 & 19.44 & 16.14 & 12.03 & 7.86 & 4.22 & 1.65 \\ \hline
\texttt{NNPDF40\_an3lo}~\cite{NNPDF40aN3LO} & $20.86^{+7.0\%}_{-7.7\%}$ & $18.99^{+8.1\%}_{-7.1\%}$ & $15.98^{+7.6\%}_{-7.6\%}$ & $11.85^{+8.7\%}_{-7.5\%}$ & $7.69^{+9.5\%}_{-8.6\%}$ & $4.17^{+11.5\%}_{-9.4\%}$ & $1.68^{+13.7\%}_{-11.6\%}$ \\ \hline
\end{tabular}}
\endgroup

    \vspace{0.5cm}
\begingroup
\scriptsize
\setlength{\tabcolsep}{2.0pt}
\renewcommand{\arraystretch}{0.90}

\resizebox{\linewidth}{!}{%
\begin{tabular}{|l||r|r|r|r|r|r|r|}
\hline
\multirow{2}{*}{\textbf{PDF set}} & \multicolumn{7}{c|}{\textbf{NNLO + NNLL}} \\
\hhline{|~||-------|}
 & $0.0$--$0.4$ & $0.4$--$0.8$ & $0.8$--$1.2$ & $1.2$--$1.6$ & $1.6$--$2.0$ & $2.0$--$2.4$ & $2.4$--$2.8$ \\ \hline
\texttt{MMHT2014(68cl)}~\cite{MMHT2014} & 22.40 & 20.52 & 17.33 & 13.13 & 8.73 & 4.92 & 2.11 \\ \hline
\texttt{ABMP16\_5\_nnlo}~\cite{ABMP16} & 21.35 & 19.47 & 16.32 & 12.11 & 7.65 & 3.91 & 1.40 \\ \hline
\texttt{CT18NNLO}~\cite{CT18} & 22.41 & 20.48 & 17.38 & 13.12 & 8.80 & 4.93 & 2.13 \\ \hline
\texttt{MSHT20an3lo}~\cite{MSHT20aN3LO} & 20.82 & 19.36 & 16.55 & 12.63 & 8.28 & 4.55 & 1.89 \\ \hline
\texttt{MSHT20nnlo}~\cite{MSHT20} & 22.07 & 20.48 & 17.41 & 13.14 & 8.77 & 4.80 & 2.00 \\ \hline
\texttt{NNPDF40\_nnlo}~\cite{NNPDF40} & 22.17 & 20.48 & 17.16 & 12.91 & 8.40 & 4.57 & 1.86 \\ \hline
\texttt{NNPDF40\_an3lo}~\cite{NNPDF40aN3LO} & $21.86^{+7.6\%}_{-6.8\%}$ & $20.23^{+6.9\%}_{-7.7\%}$ & $16.92^{+6.9\%}_{-7.8\%}$ & $12.64^{+8.5\%}_{-7.6\%}$ & $8.23^{+9.9\%}_{-8.3\%}$ & $4.54^{+11.3\%}_{-9.3\%}$ & $1.89^{+13.5\%}_{-11.6\%}$ \\ \hline
\end{tabular}}
\endgroup

  \endgroup

  \captionof{table}{Bin-integrated rapidity values $d\sigma/dy$ in pb at NNLO$_A$ + NNLL for a pseudoscalar Higgs boson of mass $m_A = 345$~GeV. 
The upper table refers to $\sqrt{s}=$ 13 TeV, the middle one to $\sqrt{s}=$ 13.6 TeV, whereas the lower one to $\sqrt{s}=$ 14 TeV.
}
  \label{tab:bins-nnll}

\vspace{0.3cm}
\end{figure}

\begin{figure}[t!]
\begingroup
    \scriptsize
    \setlength{\tabcolsep}{2.2pt}
    \renewcommand{\arraystretch}{0.90}
\begingroup
\scriptsize
\setlength{\tabcolsep}{2.0pt}
\renewcommand{\arraystretch}{0.90}

\resizebox{\linewidth}{!}{%
\begin{tabular}{|l||r|r|r|r|r|r|r|}
\hline
\multirow{2}{*}{\textbf{PDF set}} & \multicolumn{7}{c|}{\textbf{NNLO + $\overline{\mathrm{NNLL}}$}} \\
\hhline{|~||-------|}
 & $0.0$--$0.4$ & $0.4$--$0.8$ & $0.8$--$1.2$ & $1.2$--$1.6$ & $1.6$--$2.0$ & $2.0$--$2.4$ & $2.4$--$2.8$ \\ \hline
\texttt{MMHT2014(68cl)}~\cite{MMHT2014} & 20.99 & 19.30 & 16.06 & 12.02 & 7.87 & 4.31 & 1.77 \\ \hline
\texttt{ABMP16\_5\_nnlo}~\cite{ABMP16} & 19.86 & 18.12 & 15.02 & 11.00 & 6.82 & 3.35 & 1.11 \\ \hline
\texttt{CT18NNLO}~\cite{CT18} & 20.85 & 19.11 & 16.07 & 12.01 & 7.88 & 4.33 & 1.77 \\ \hline
\texttt{MSHT20an3lo}~\cite{MSHT20aN3LO} & 19.64 & 18.16 & 15.20 & 11.48 & 7.47 & 3.97 & 1.58 \\ \hline
\texttt{MSHT20nnlo}~\cite{MSHT20} & 20.66 & 19.18 & 16.06 & 12.11 & 7.84 & 4.18 & 1.67 \\ \hline
\texttt{NNPDF40\_nnlo}~\cite{NNPDF40} & 20.75 & 18.89 & 15.91 & 11.76 & 7.53 & 4.00 & 1.52 \\ \hline
\texttt{NNPDF40\_an3lo}~\cite{NNPDF40aN3LO} & $20.44^{+14.9\%}_{-11.5\%}$ & $18.79^{+14.9\%}_{-12.2\%}$ & $15.63^{+15.6\%}_{-12.0\%}$ & $11.56^{+16.4\%}_{-12.8\%}$ & $7.42^{+17.7\%}_{-13.5\%}$ & $3.98^{+19.5\%}_{-15.3\%}$ & $1.54^{+23.1\%}_{-16.5\%}$ \\ \hline
\end{tabular}}
\endgroup

    \vspace{0.5cm}
\begingroup
\scriptsize
\setlength{\tabcolsep}{2.0pt}
\renewcommand{\arraystretch}{0.90}

\resizebox{\linewidth}{!}{%
\begin{tabular}{|l||r|r|r|r|r|r|r|}
\hline
\multirow{2}{*}{\textbf{PDF set}} & \multicolumn{7}{c|}{\textbf{NNLO + $\overline{\mathrm{NNLL}}$}} \\
\hhline{|~||-------|}
 & $0.0$--$0.4$ & $0.4$--$0.8$ & $0.8$--$1.2$ & $1.2$--$1.6$ & $1.6$--$2.0$ & $2.0$--$2.4$ & $2.4$--$2.8$ \\ \hline
\texttt{MMHT2014(68cl)}~\cite{MMHT2014} & 22.63 & 20.90 & 17.49 & 13.26 & 8.83 & 4.92 & 2.09 \\ \hline
\texttt{ABMP16\_5\_nnlo}~\cite{ABMP16} & 21.60 & 19.72 & 16.42 & 12.14 & 7.70 & 3.88 & 1.37 \\ \hline
\texttt{CT18NNLO}~\cite{CT18} & 22.57 & 20.83 & 17.57 & 13.22 & 8.82 & 4.91 & 2.10 \\ \hline
\texttt{MSHT20an3lo}~\cite{MSHT20aN3LO} & 21.18 & 19.72 & 16.73 & 12.71 & 8.39 & 4.55 & 1.88 \\ \hline
\texttt{MSHT20nnlo}~\cite{MSHT20} & 22.52 & 20.71 & 17.46 & 13.30 & 8.79 & 4.78 & 1.98 \\ \hline
\texttt{NNPDF40\_nnlo}~\cite{NNPDF40} & 22.55 & 20.80 & 17.32 & 12.96 & 8.50 & 4.60 & 1.82 \\ \hline
\texttt{NNPDF40\_an3lo}~\cite{NNPDF40aN3LO} & $22.29^{+14.3\%}_{-12.1\%}$ & $20.33^{+15.5\%}_{-11.6\%}$ & $17.15^{+15.2\%}_{-12.1\%}$ & $12.76^{+16.5\%}_{-12.1\%}$ & $8.32^{+17.5\%}_{-13.4\%}$ & $4.55^{+20.0\%}_{-14.4\%}$ & $1.86^{+22.6\%}_{-16.8\%}$ \\ \hline
\end{tabular}}
\endgroup

    \vspace{0.5cm}
\begingroup
\scriptsize
\setlength{\tabcolsep}{2.0pt}
\renewcommand{\arraystretch}{0.90}

\resizebox{\linewidth}{!}{%
\begin{tabular}{|l||r|r|r|r|r|r|r|}
\hline
\multirow{2}{*}{\textbf{PDF set}} & \multicolumn{7}{c|}{\textbf{NNLO + $\overline{\mathrm{NNLL}}$}} \\
\hhline{|~||-------|}
 & $0.0$--$0.4$ & $0.4$--$0.8$ & $0.8$--$1.2$ & $1.2$--$1.6$ & $1.6$--$2.0$ & $2.0$--$2.4$ & $2.4$--$2.8$ \\ \hline
\texttt{MMHT2014(68cl)}~\cite{MMHT2014} & 23.94 & 21.95 & 18.58 & 14.12 & 9.44 & 5.35 & 2.33 \\ \hline
\texttt{ABMP16\_5\_nnlo}~\cite{ABMP16} & 22.75 & 20.77 & 17.44 & 13.00 & 8.26 & 4.26 & 1.54 \\ \hline
\texttt{CT18NNLO}~\cite{CT18} & 23.93 & 21.90 & 18.63 & 14.11 & 9.51 & 5.36 & 2.34 \\ \hline
\texttt{MSHT20an3lo}~\cite{MSHT20aN3LO} & 22.25 & 20.70 & 17.74 & 13.58 & 8.96 & 4.96 & 2.08 \\ \hline
\texttt{MSHT20nnlo}~\cite{MSHT20} & 23.58 & 21.91 & 18.66 & 14.14 & 9.48 & 5.23 & 2.20 \\ \hline
\texttt{NNPDF40\_nnlo}~\cite{NNPDF40} & 23.70 & 21.91 & 18.40 & 13.90 & 9.09 & 4.99 & 2.05 \\ \hline
\texttt{NNPDF40\_an3lo}~\cite{NNPDF40aN3LO} & $23.37^{+15.0\%}_{-11.3\%}$ & $21.64^{+14.3\%}_{-12.1\%}$ & $18.14^{+14.5\%}_{-12.3\%}$ & $13.60^{+16.3\%}_{-12.3\%}$ & $8.90^{+17.9\%}_{-13.1\%}$ & $4.95^{+19.7\%}_{-14.4\%}$ & $2.08^{+22.4\%}_{-16.9\%}$ \\ \hline
\end{tabular}}
\endgroup

  \endgroup

  \captionof{table}{Bin-integrated rapidity values $d\sigma/dy$ in pb at NNLO$_A$ + $\overline{\mathrm{NNLL}}$ for a pseudoscalar Higgs boson of mass $m_A = 345$~GeV. 
The upper table refers to $\sqrt{s}=$ 13 TeV, the middle one to $\sqrt{s}=$ 13.6 TeV, whereas the lower one to $\sqrt{s}=$ 14 TeV.
}
  \label{tab:bins-nnllbar}
  
\end{figure}

Figures~\ref{fig:fo-vs-foNSV} and~\ref{fig:foSV-vs-foNSV} present the pseudoscalar Higgs rapidity distribution at fixed-order NNLO$_A$ and with resummation at NNLL and $\overline{\mathrm{NNLL}}$ accuracy. The  corresponding numerical values are listed bin-by-bin in the sets of Tables~\ref{tab:bins-nnlo} (NNLO$_A$), \ref{tab:bins-nnll} (NNLO$_A$ + NNLL) and~\ref{tab:bins-nnllbar} (NNLO$_A$ + $\overline{\mathrm{NNLL}}$), respectively. The three panels of each set of Tables
correspond to different center of mass energies: $\sqrt{s} = 13, 13.6$ and $14$ TeV. The 7-point scale-variation band is shown for the \texttt{NNPDF40\_an3lo} PDF set. The comparison across PDF sets shows that the predictions from \texttt{MMHT2014(68cl)}, \texttt{MSHT20nnlo}, \texttt{NNPDF40\_nnlo} and \texttt{CT18NNLO} remain closely aligned with each other in the central rapidity region consistently at all three center-of-mass energies, agreeing to within 1.6\% or better in the bin $|y| < 0.4$.

Next, looking at the two approximate N3LO sets relative to their NNLO counterparts, we find that \texttt{MSHT20an3lo} predicts values consistently about 4-6\% lower than \texttt{MSHT20nnlo} across all rapidity bins and all three energies, while \texttt{NNPDF40\_an3lo} tracks \texttt{NNPDF40\_nnlo} to within about 2\%, lying slightly below it at central rapidity and slightly above it in the forward region. The two approximate N3LO sets therefore behave rather differently, and the shift is not a generic feature of those fits. The downward shift of \texttt{MSHT20an3lo} is large enough that, in the central bin $|y| < 0.4$, it gives the smallest prediction of all sets considered here, 17.21 pb at $\sqrt{s} = 13$ TeV compared with 18.07 pb for \texttt{MSHT20nnlo}. The same pattern is found after resummation, indicating that the difference originates in the PDFs themselves rather than in the perturbative corrections.

A different pattern is observed for \texttt{ABMP16\_5\_nnlo}, evaluated with
$m_t = 172.5$~GeV, which yields systematically smaller values than almost all other sets,
for both fixed-order and resummed results and at all three center-of-mass energies. At
$\sqrt{s} = 13$~TeV and fixed order, it predicts $17.45$~pb in the central bin $|y| < 0.4$,
which is $2$--$5\%$ below all other sets except \texttt{MSHT20an3lo}, the only one lying
slightly lower. This offset reflects the smaller value of $\alpha_s(M_Z) = 0.1147$ preferred
by the \texttt{ABMP16\_5\_nnlo} fit, compared with $0.1180$ for all other sets used here. The gluon-fusion cross section is particularly sensitive to this value, since it depends on $\alpha_s^2$  already at Born level. The separation becomes considerably more pronounced in the forward rapidity region of $2.4 < |y| < 2.8$, where \texttt{ABMP16\_5\_nnlo} gives $0.86$~pb, ranging from
$27\%$ below \texttt{NNPDF40\_nnlo}, the closest set, to $38\%$ below
\texttt{MMHT2014(68cl)} and \texttt{CT18NNLO}, the farthest. Such a large gap cannot be
attributed to $\alpha_s$ alone, since its effect is essentially uniform in rapidity. At Born
level, the rapidity fixes the momentum fractions of the incoming partons,
$x^0_{1,2} = (m_A/\sqrt{s})\, e^{\pm y}$, 
cf.\  Eq.~\eqref{eq:born_momentum_fractions},
so that for $m_A = 345$~GeV at $\sqrt{s} = 13$~TeV
the central rapidity bin probes $x^0_1 \approx x^0_2 \approx 0.03$, whereas the bin $2.4 < |y| < 2.8$
corresponds to strongly asymmetric configurations, with $x^0_1 \approx 0.3$--$0.4$ and
$x^0_2$ of order $2 \times 10^{-3}$. The forward bins are therefore sensitive to the gluon
density at large $x$, precisely the region in which the global PDF fits differ most. For instance, at
$\mu = 345$~GeV the gluon distributions of the PDF sets used here agree to better than $2\%$ at
$x = 0.03$, but spread by more than $20\%$ at $x = 0.36$, where \texttt{ABMP16\_5\_nnlo}
gives the smallest value and \texttt{NNPDF40\_nnlo} the second smallest. This accounts both
for the size of the forward-bin deficit of \texttt{ABMP16\_5\_nnlo} and for the fact that
\texttt{NNPDF40\_nnlo} is the set closest to it there. The gap decreases slightly as the
center-of-mass energy increases, and the same pattern persists after resummation.

\begin{figure}[t!]
  \centering
  \includegraphics[width=\linewidth]{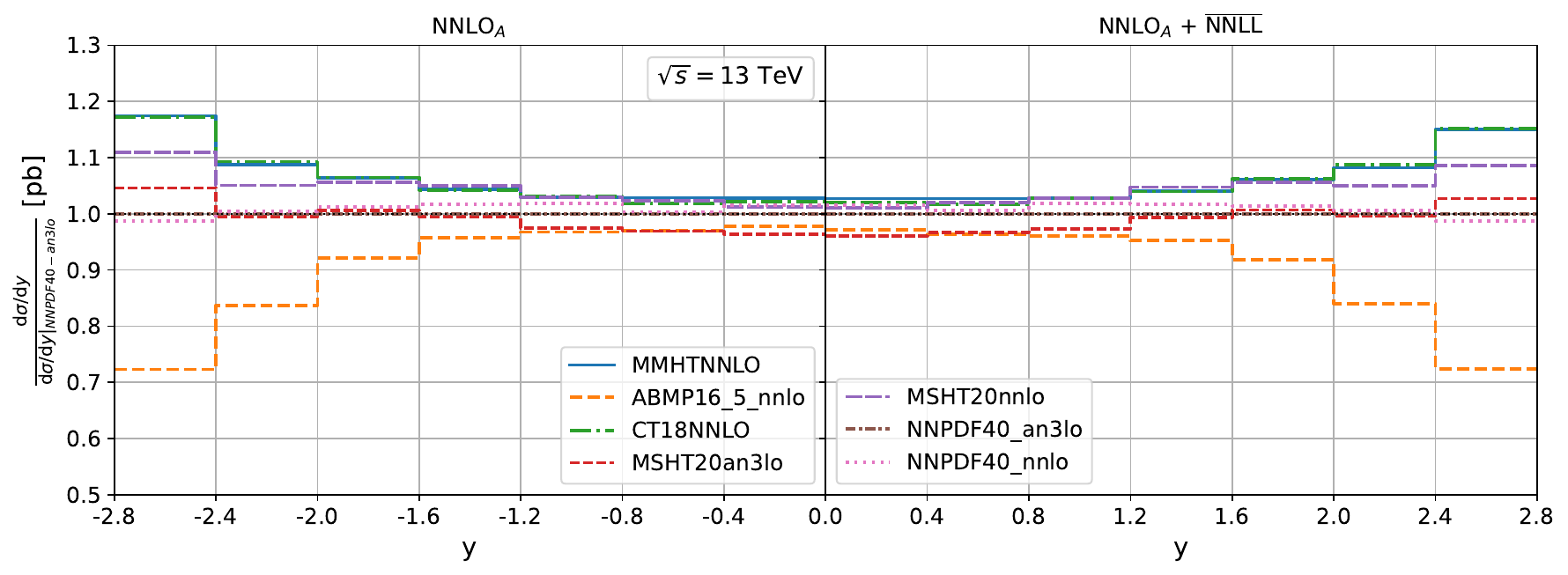}
  \includegraphics[width=\linewidth]{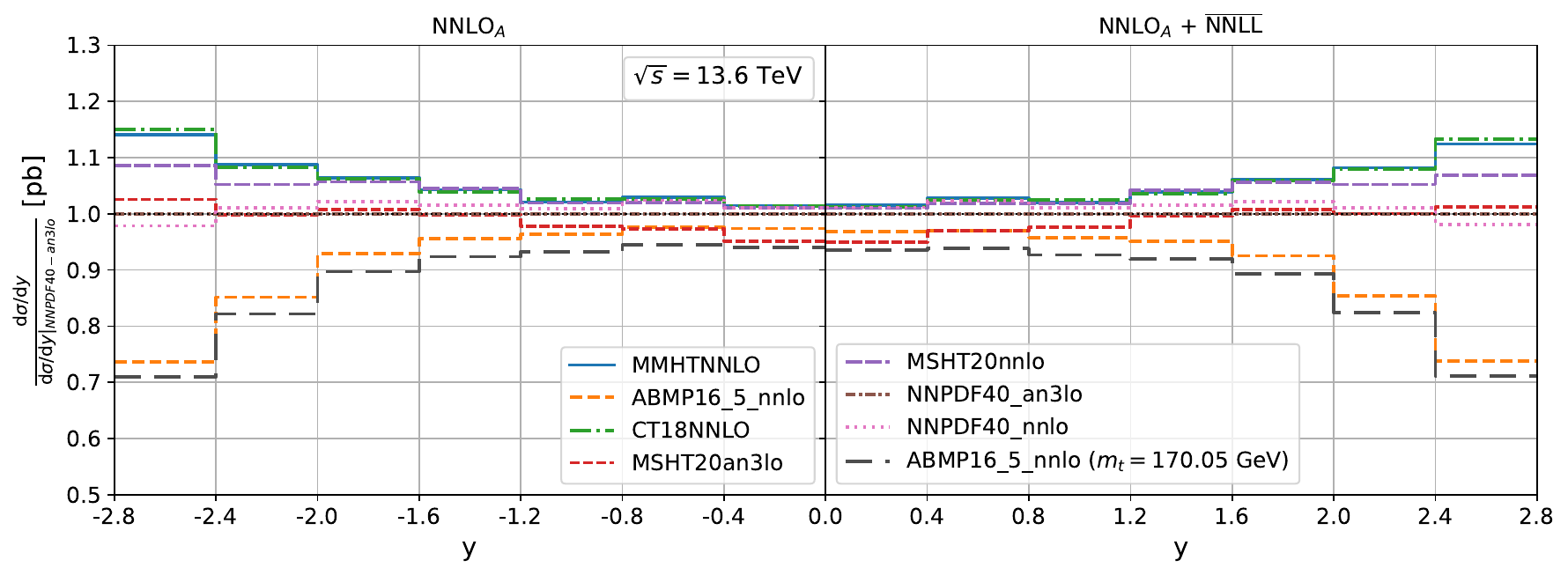}
  \includegraphics[width=\linewidth]{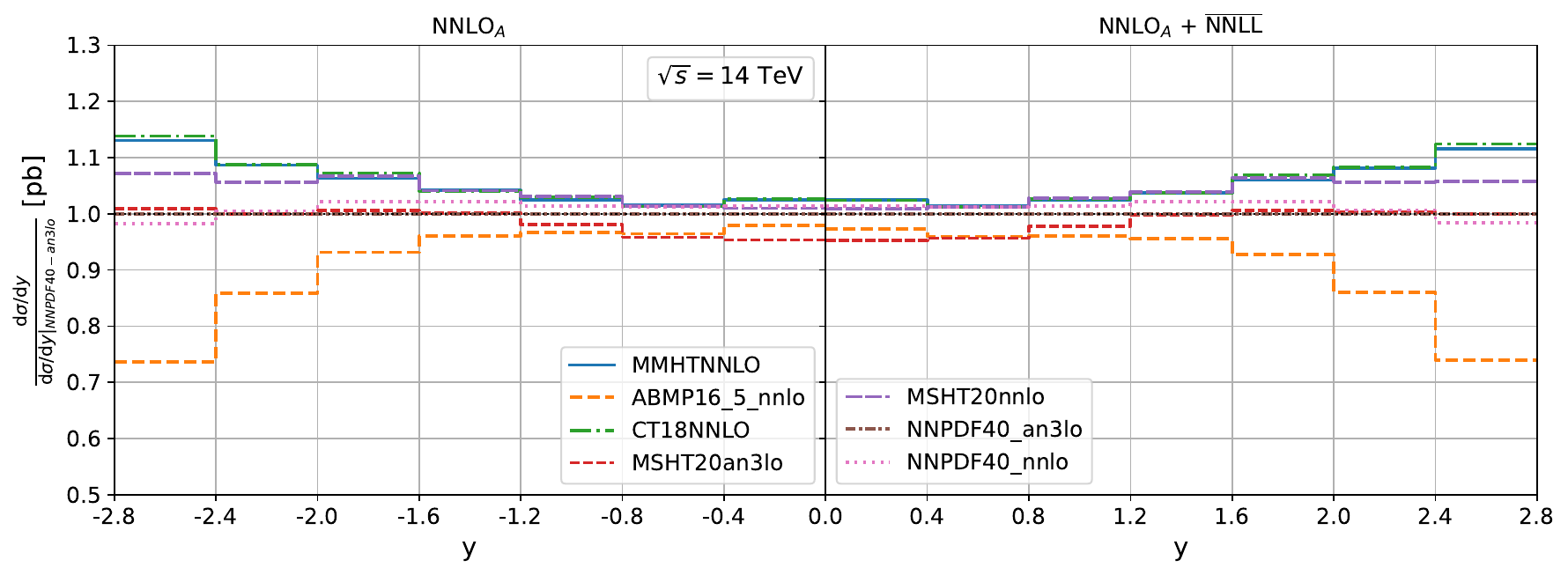}
  \caption{Ratio of the NNLO$_A$(left) and NNLO$_A$+$\overline{\mathrm{NNLL}}$ (right) predictions for the bin-integrated rapidity distribution, normalized to the central values corresponding to the \texttt{NNPDF40\_an3lo} set. The solid and dashed curves correspond to different PDF sets, and the horizontal line at unity marks the reference prediction.
The upper panel refers to $\sqrt{s}=$ 13 TeV, the middle one to $\sqrt{s}=$ 13.6 TeV, whereas the lower one to $\sqrt{s}=$ 14 TeV.
}

  \label{fig:fo-vs-foNSV-ratio}

\vspace{0.75em}
\end{figure}

\begin{figure}[t!]
  \centering
  \includegraphics[width=\linewidth]{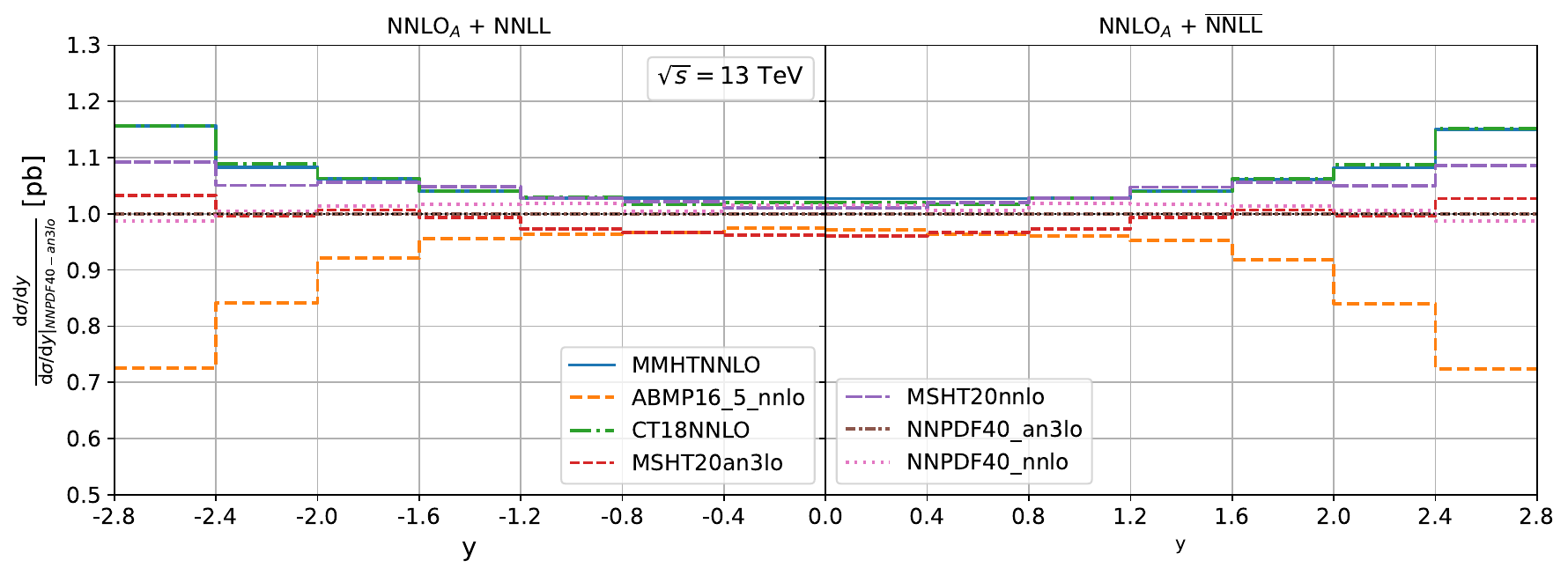}
  \includegraphics[width=\linewidth]{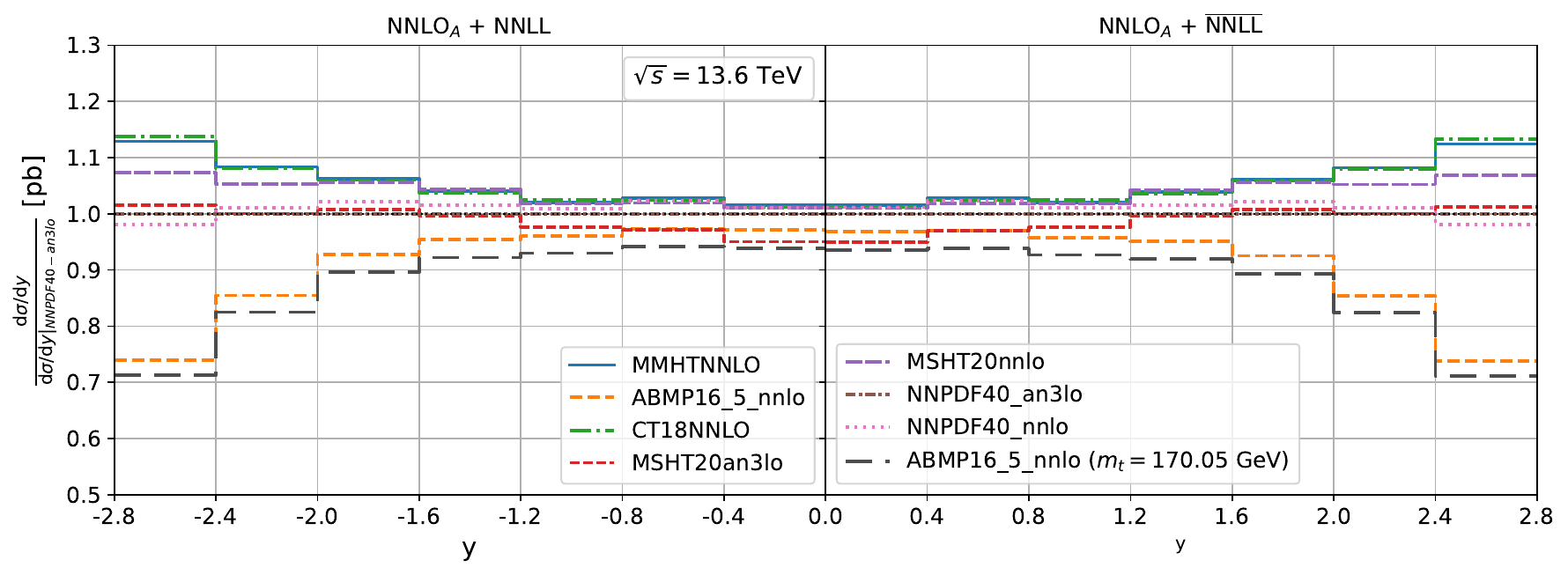}
  \includegraphics[width=\linewidth]{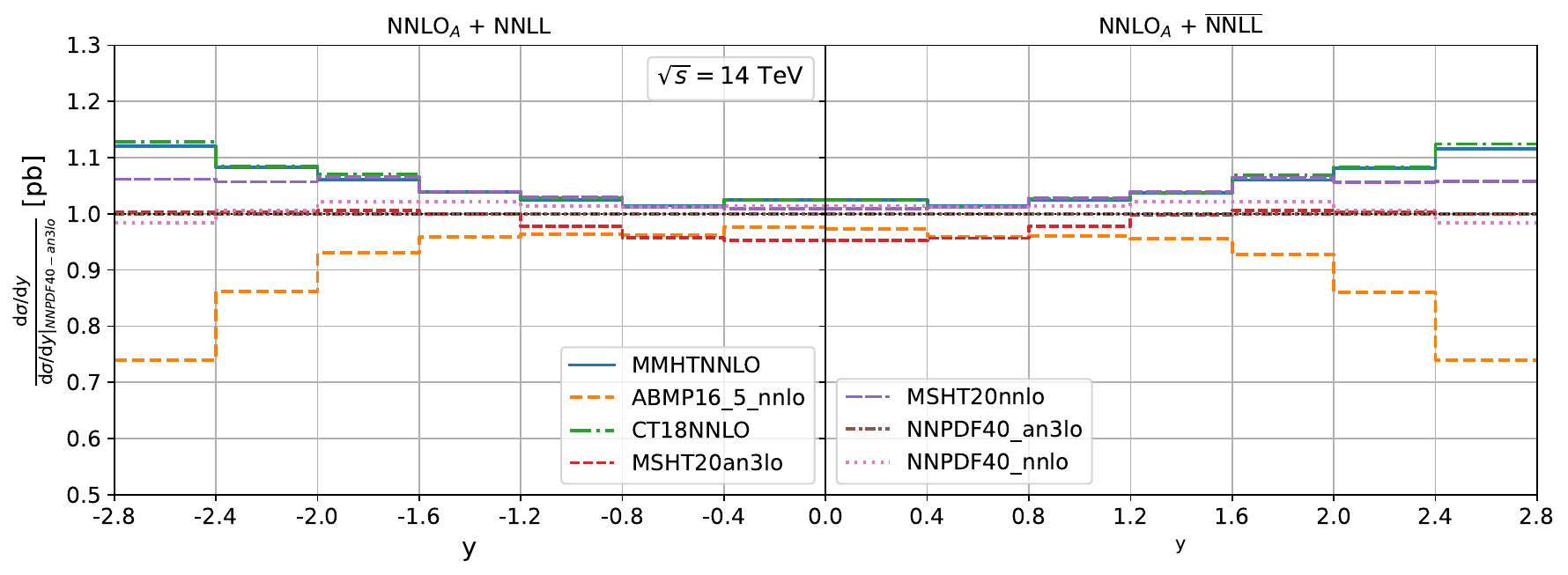}
  \caption{Ratio of the NNLO$_A$+NNLL (left) and NNLO$_A$+$\overline{\mathrm{NNLL}}$ (right) predictions for the bin-integrated rapidity distribution, normalized to the central values of the \texttt{NNPDF40\_an3lo} set. The solid and dashed curves correspond to different PDF sets, and the horizontal line at unity marks the reference prediction.
The upper panel refers to $\sqrt{s}=$ 13 TeV, the middle one to $\sqrt{s}=$ 13.6 TeV, whereas the lower one to $\sqrt{s}=$ 14 TeV.
}

  \label{fig:foSV-vs-foNSV-ratio}

\vspace{0.75em}

\end{figure}

We have also shown the effect of running \texttt{ABMP16\_5\_nnlo} with its
own preferred top-quark pole mass value, $m_t = 170.05$~GeV, at $\sqrt{s} = 13.6$~TeV in
Figures~\ref{fig:fo-vs-foNSV}--\ref{fig:foSV-vs-foNSV-ratio}. Using this smaller value lowers the prediction by $3.1$--$3.6\%$ compared to
the \texttt{ABMP16\_5\_nnlo} result at $m_t = 172.5$~GeV. Within the numerical accuracy, this relative shift
is the same in every rapidity bin. It is also the same at fixed order and after SV and
SV+NSV resummation. In Figures~\ref{fig:fo-vs-foNSV} and \ref{fig:foSV-vs-foNSV} the two \texttt{ABMP16\_5\_nnlo} curves seem to come closer at forward
rapidity, but this is only because the cross section itself is smaller there. Their ratio
does not change.

This uniformity follows from the way the top-quark mass enters our
calculation. The mass appears in the logarithms $\ln(m_A^2/m_t^2)$ and
$\ln(\mu_R^2/m_t^2)$ in the Wilson coefficients, in the ratio ${\cal R_{AH}}$ and in the
coefficient functions. These terms are suppressed by powers of $a_s$ and change the result
only at the per-mille level for the two mass values considered here. The dominant dependence
comes instead from the Born normalisation through the combination $\tau_t$ defined in
Eq.~\eqref{eq:bornratio}, which factorises from the rapidity and the scale dependence. For
$m_A = 345$~GeV, the value $m_t = 172.5$~GeV gives $\tau_t = 1$, which is exactly the
$t\bar t$ threshold. The Born factor is maximal there, so moving to $m_t = 170.05$~GeV
reduces it by $3.35\%$. This agrees with what we observe in all rapidity bins.
Since the shift is uniform, using the $m_t$ preferred by \texttt{ABMP16\_5\_nnlo} moves predictions with this set slightly further away from those obtained with other PDF sets rather than closer to them. At SV+NSV accuracy
and $\sqrt{s} = 13.6$~TeV, \texttt{ABMP16\_5\_nnlo} goes from $2.0\%$ above the lowest of
the other sets to $1.5\%$ below it in the central bin $|y| < 0.4$. In the forward bin
$2.4 < |y| < 2.8$ the gap to the nearest set grows from $24.7\%$ to $27.4\%$. This shows how
sensitive the predictions are to the value of $m_t$, and that we need good control even on
this quantity in order to disentangle BSM effects in central measurements. This will become
particularly important once scale uncertainties are reduced by higher-order calculations or
by resumming logarithms beyond the NSV level.

To understand the collider-energy dependence of the predictions, we compare
the bin-integrated rapidity distributions across $\sqrt{s} = 13$, $13.6$ and $14$~TeV for
the \texttt{NNPDF40\_an3lo} set. At fixed order (Table~\ref{tab:bins-nnlo}), the cross-section in the central bin $|y| < 0.4$ grows moderately with energy. It goes from $17.86$~pb at $13$~TeV to $19.52$~pb at $13.6$~TeV and
to $20.46$~pb at $14$~TeV, an increase of about $15\%$ between the lowest and the highest
energy. The forward bin $2.4 < |y| < 2.8$ grows much more steeply, from $1.18$~pb to
$1.44$~pb and then to $1.63$~pb, which is an increase of about $38\%$. The same pattern
holds after adding the SV and SV+NSV resummed results. This indicates that the change in the
shape of the rapidity distribution with center-of-mass energy is already set at fixed order.

The SV+NSV resummation produces a substantial enhancement over the
fixed-order NNLO$_A$ result, as can be seen by comparing Tables~\ref{tab:bins-nnlo} and \ref{tab:bins-nnllbar}. 
In the central bin
region, this enhancement is $14\%$ across all PDF sets and at all three center-of-mass
energy values. The enhancement is larger and more PDF-dependent in the higher rapidity
regions. At $13$~TeV in the bin $2.4 < |y| < 2.8$ it ranges from about $27\%$
(\texttt{MMHT2014(68cl)}, \texttt{CT18NNLO} and \texttt{MSHT20nnlo}) to about $30\%$
(\texttt{NNPDF40\_an3lo}), with the sets 
\texttt{NNPDF40\_nnlo}, \texttt{NNPDF40\_an3lo}
and \\
\texttt{ABMP16\_5\_nnlo} sitting towards
the upper end of this range and the others towards the lower end. 
This indicates that while the overall size of the resummation effect is governed mainly by the
kinematic region probed, the predictions at higher rapidity retain a modest dependence on
the PDF set used. As discussed above, the forward bins probe the gluon at large $x$, where
the various fits differ more among each other.

The fixed-order NNLO$_A$ scale uncertainty band of \texttt{NNPDF40\_an3lo}
is roughly uniform across rapidity bins, remaining close to $\pm 9\%$ in the central bin
$|y| < 0.4$ at all three energies and widening only mildly to about $\pm 10\%$ in the
forward bin $2.4 < |y| < 2.8$. When we include SV+NSV resummation effects as shown in
Table~\ref{tab:bins-nnllbar}, the scale uncertainty is no longer uniform. It increases from about
$(+15\%, -12\%)$ in the central bin to about $(+23\%, -17\%)$ in the forward bin
$2.4 < |y| < 2.8$, and this pattern is the same at all three energies. The central-bin band
is therefore about $1.5$ times wider than the fixed-order one, and the forward-bin band
about twice as wide.

Next, we compare the SV-resummed (Table~\ref{tab:bins-nnll}) and (SV+NSV)-resummed (Table~\ref{tab:bins-nnllbar}) results to isolate the effect of the NSV logarithms. With SV logarithms alone the
central-bin band is about $(+7\%, -7\%)$, which is in fact narrower than the fixed-order
one. Once the NSV terms are included it widens to about $(+15\%, -12\%)$. The same behaviour
is found in the forward bin, where the band goes from about $(+14\%, -11\%)$ with SV to
about $(+23\%, -17\%)$ with SV+NSV. This pattern is stable across $\sqrt{s} = 13$, $13.6$
and $14$~TeV. The growth of the band is therefore driven entirely by the NSV logarithms,
while the SV resummation alone improves the scale stability with respect to the fixed-order
result.

The growth in the resummed scale-uncertainty band requires some physical
interpretation and understanding. The inclusion of NSV logarithms brings genuine theoretical
improvement, since it captures a class of large threshold-enhanced contributions beyond pure
SV resummation, extending the reach of the resummation formalism closer to the true
all-orders result. This added accuracy, however, comes at a cost which is worth mentioning.
At NNLL accuracy, the resummed logarithms are still truncated beyond NSV, so residual
$\mu_F$-dependent terms of next-to-next-to-soft virtual (NNSV) order are not cancelled
between the resummed and matched fixed-order pieces. It is this uncancelled residual that
widens the central-bin scale uncertainty band, from about $\pm 9\%$ at fixed order to about
$(+15\%, -12\%)$ with SV+NSV resummation. The effect appears only once the NSV terms are
included, since with SV logarithms alone the band is about $(+7\%, -7\%)$ and is thus
narrower than at fixed order. This supports the above interpretation, because the NNSV
residual can only arise once NSV terms are present in the resummed exponent. We therefore
regard the enlarged band as a more realistic uncertainty estimate, rather than a sign that
the resummed prediction is less reliable than the fixed-order one. It is a natural target
for future reduction, either by extending the matching to N3LL accuracy or by including the
exact NNSV terms.

To illustrate the spread among PDF predictions, Figure~\ref{fig:fo-vs-foNSV-ratio} shows the
bin-integrated rapidity distribution at NNLO$_A$ and NNLO$_A$+$\overline{\rm NNLL}$
normalized to the central \texttt{NNPDF40\_an3lo} prediction, while Figure~\ref{fig:foSV-vs-foNSV-ratio} compares the SV
(NNLO$_A$+NNLL) and SV+NSV (NNLO$_A$+$\overline{\rm NNLL}$) resummed predictions on the same
normalized basis, for each of the three center-of-mass energies. In the central rapidity
region all seven sets lie within $7\%$ of each other, and this holds at fixed order as well
as after resummation. In the forward region the picture is different. There the seven sets
span $62\%$ at fixed order at $13$~TeV, but this number is set almost entirely by
\texttt{ABMP16\_5\_nnlo}, which lies at the lower edge. Leaving it aside, the remaining six
sets span $19\%$ at the same energy. We quote both numbers in the following, since the first
gives the full spread among the sets we use and the second shows how much of it comes from a
single fit.

When we compare fixed-order to SV+NSV resummed predictions, we find that the
spread is essentially unchanged in the central rapidity region ($7\%$ at all three
energies), but the PDF spread narrows appreciably in the higher rapidity regions once we add
resummation effects. For the six sets other than \texttt{ABMP16\_5\_nnlo}, the spread
decreases from $18.8\%$ (fixed order) to $16.4\%$ (SV+NSV resummed) at $13$~TeV, from
$17.7\%$ to $15.4\%$ at $13.6$~TeV and from $16.2\%$ to $14.1\%$ at $14$~TeV. Including
\texttt{ABMP16\_5\_nnlo} the same numbers are $61.6\%$ to $59.5\%$, $56.6\%$ to $53.3\%$ and
$55.0\%$ to $51.9\%$. The spread in the high rapidity region also decreases somewhat with
increasing collider energy, independent of resummation. Comparing the SV and SV+NSV resummed
predictions (Figure~\ref{fig:foSV-vs-foNSV-ratio}) allows to appreciate the effect of the NSV logarithms and shows that
the central-bin spread remains essentially unchanged, while the forward-bin spread narrows
only modestly further at each energy ($17.5\% \to 16.4\%$ at $13$~TeV, $15.8\% \to 15.4\%$
at $13.6$~TeV and $14.5\% \to 14.1\%$ at $14$~TeV). This indicates that most of the spread
reduction at higher rapidity occurs already with SV resummation alone, with the additional
NSV terms contributing only a small further narrowing. \texttt{ABMP16\_5\_nnlo} itself
remains well separated from the other sets in the higher rapidity regions throughout. It
falls $24.7$--$27.0\%$ below the lowest of them at $m_t = 172.5$~GeV, and $27.3$--$27.5\%$
at $m_t = 170.05$~GeV, regardless of resummation order, with this gap decreasing only mildly
as $\sqrt{s}$ increases.

\section{Conclusions}
We have extended our previous study of pseudoscalar Higgs boson production by
incorporating NSV logarithms at NNLL accuracy and by comparing predictions across several
modern PDFs. The analysis focused on bin-integrated rapidity spectra and was designed to
separate two sources of theoretical systematics: the impact of resummation beyond NNLO and
the dependence on the choice of PDF set.

The resummed predictions lie systematically above the fixed-order results in
every rapidity bin. The size of the shift is about $14\%$ in the central bin and grows to
$27$--$30\%$ in the forward bin $2.4 < |y| < 2.8$, so the effect of the resummation becomes
more important as the rapidity increases. When comparing SV and NSV resummation, the
inclusion of NSV contributions enhances the cross section in all rapidity regions. The
scale-variation pattern was illustrated using the \texttt{NNPDF40\_an3lo} set with the
standard 7-point prescription. With SV logarithms alone the scale uncertainty band  in the central bin is narrower
than the band at fixed order, while the inclusion of the NSV terms widens it from about
$\pm 9\%$ at fixed order to about $(+15\%, -12\%)$. We interpret this as the effect of the
uncancelled NNSV terms, which are still missing at this accuracy. Predictions for the other
PDF sets were displayed at central scales.

Among the PDF sets, \texttt{MMHT2014(68cl)}, \texttt{MSHT20nnlo},
\texttt{NNPDF40\_nnlo} and \texttt{CT18NNLO} yield closely aligned predictions, whereas \texttt{ABMP16\_5\_nnlo} 
systematically gives smaller cross sections in both fixed-order and resummed cases,
with the deviation becoming more evident at forward rapidities. 
The behaviour in the central region can be traced back to the smaller $\alpha_s(M_Z)$ value
of the \texttt{ABMP16\_5\_nnlo} fit with respect to other fits, whereas in the forward region, corresponding to large $x$ values,  it is
dominated by the smaller gluon density of the \texttt{ABMP16\_5\_nnlo} fit with respect to other fits. 
The two approximate N3LO sets behave
differently one from each other. \texttt{MSHT20an3lo} predicts values about $4$--$6\%$ lower
than \texttt{MSHT20nnlo} in all bins, while \texttt{NNPDF40\_an3lo} stays within about $2\%$
of \texttt{NNPDF40\_nnlo}. We have also studied the effect of using the pole top-quark mass preferred by the \texttt{ABMP16\_5\_nnlo} fit, i.e. $m_t = 170.05$~GeV, which lowers the predictions of this set by
about $3.4\%$ in every rapidity bin with respect to the case $m_t = 172.5$~GeV. These observations underline the value of performing a
PDF-variation study alongside resummation where the two ingredients probe complementary
aspects of the theoretical uncertainty and together provide a more comprehensive picture of
the current precision.

Overall, the results presented here offer a compact benchmark for
pseudoscalar Higgs phenomenology at the LHC. They motivate extending the analysis to higher
logarithmic accuracy and to improved treatments of heavy-quark mass effects and electroweak
corrections, and they point to the usefulness of propagating dedicated PDF uncertainties in
future work.

\section*{Acknowledgements}

\paragraph{Funding information}
This research is supported by the Deutsche Forschungsgemeinschaft (DFG, German Research Foundation) under grant
409651613 - FOR 2926 (\textit{Next Generation perturbative QCD for Hadron Structure: Preparing for the EIC}), by the ERC Advanced Grant 101095857 \textit{Conformal-EIC} and by the Spanish Government and ERDF/EU - Agencia Estatal de Investigaci\'on MCIN/AEI/10.13039/501100011033,  Grants No. PID2023-146220NB-I00, No. EUR2025-164820, and No. CEX2023-001292-S. The work of ST is supported by Generalitat Valenciana, Grant No. CIAPOS/2024/469.

\bibliography{references}

@article{AH:2020qoa,
    author = "A H, Ajjath and Mukherjee, Pooja and Ravindran, V. and Sankar, Aparna and Tiwari, Surabhi",
    title = "{Next-to-soft corrections for Drell-Yan and Higgs boson rapidity distributions beyond N$^3$LO}",
    eprint = "2010.00079",
    archivePrefix = "arXiv",
    primaryClass = "hep-ph",
    doi = "10.1103/PhysRevD.103.L111502",
    journal = "Phys. Rev. D",
    volume = "103",
    pages = "L111502",
    year = "2021"
}

@article{Garzelli:2026ctb,
    author = "Garzelli, Maria Vittoria and Limatola, Giovanni and Moch, Sven-Olaf and Steinhauser, Matthias and Zenaiev, Oleksandr",
    title = "{Threshold Top-Quark Pair-Production: Cross Sections and Key Uncertainties}",
    eprint = "2604.09485",
    archivePrefix = "arXiv",
    primaryClass = "hep-ph",
    month = "4",
    year = "2026"
}

@article{ParticleDataGroup:2026mpi,
    author = "Takahashi, F. and others",
    collaboration = "Particle Data Group",
    title = "{Review of Particle Physics}",
    doi = "10.1142/s0217751x26300115",
    journal = "Int. J. Mod. Phys. A",
    volume = "41",
    number = "22",
    pages = "2630011",
    year = "2026"
}

@article{CMS:2025kzt,
    author = "Hayrapetyan, Aram and others",
    collaboration = "CMS",
    title = "{Observation of a pseudoscalar excess at the top quark pair production threshold}",
    eprint = "2503.22382",
    archivePrefix = "arXiv",
    primaryClass = "hep-ex",
    reportNumber = "CMS-TOP-24-007, CERN-EP-2025-061",
    doi = "10.1088/1361-6633/adf7d3",
    journal = "Rept. Prog. Phys.",
    volume = "88",
    number = "8",
    pages = "087801",
    year = "2025"
}

@article{ATLAS:2025mvr,
    collaboration = "ATLAS",
    title = "{Observation of a cross-section enhancement near the $t\bar{t}$ production threshold in $\sqrt{s}$ =13 TeV pp collisions with the ATLAS detector}",
    reportNumber = "ATLAS-CONF-2025-008",
    month = "7",
    year = "2025"
}

@article{Ref:MSSM_Higgs,
    author = "Carena, Marcela and Haber, Howard E.",
    title = "{Higgs Boson Theory and Phenomenology}",
    eprint = "hep-ph/0208209",
    archivePrefix = "arXiv",
    reportNumber = "FERMILAB-PUB-02-114-T, SCIPP-02-07",
    doi = "10.1016/S0146-6410(02)00177-1",
    journal = "Prog. Part. Nucl. Phys.",
    volume = "50",
    pages = "63--152",
    year = "2003"
}

@article{Sterman:1987,
  author = {Sterman, G.},
  title = {Summation of Large Corrections to Short Distance Hadronic Cross-Sections},
  journal = {Nucl. Phys. B},
  volume = {281},
  pages = {310},
  year = {1987},
  doi = {10.1016/0550-3213(87)90258-6}
}

@article{Catani:1989ne,
  author = {Catani, S. and Trentadue, L.},
  title = {Resummation of the {QCD} Perturbative Series for Hard Processes},
  journal = {Nucl. Phys. B},
  volume = {327},
  pages = {323--352},
  year = {1989},
  doi = {10.1016/0550-3213(89)90273-3}
}

@article{Becher:2006nr,
  author = {Becher, T. and Neubert, M.},
  title = {Threshold resummation in momentum space from effective field theory},
  journal = {Phys. Rev. Lett.},
  volume = {97},
  pages = {082001},
  year = {2006},
  doi = {10.1103/PhysRevLett.97.082001},
  eprint = {hep-ph/0605050},
  archivePrefix = {arXiv},
  primaryClass = {hep-ph}
}

@article{Arxiv2309_14833,
    author = "Ravindran, V. and Sankar, Aparna and Tiwari, Surabhi",
    title = "{Rapidity distribution of pseudoscalar Higgs boson to $NNLO_A+ \mathrm{\overline{NNLL}}$}",
    eprint = "2309.14833",
    archivePrefix = "arXiv",
    primaryClass = "hep-ph",
    reportNumber = "IMSc-/2022/03, MPP-2023-189, TTP23-040, P3H-23-065",
    doi = "10.1103/PhysRevD.110.016019",
    journal = "Phys. Rev. D",
    volume = "110",
    number = "1",
    pages = "016019",
    year = "2024"
}

@article{CT18,
    author = "Hou, Tie-Jiun and others",
    title = "{New CTEQ global analysis of quantum chromodynamics with high-precision data from the LHC}",
    eprint = "1912.10053",
    archivePrefix = "arXiv",
    primaryClass = "hep-ph",
    reportNumber = "MSUHEP-19-025, PITT-PACC-1911, SMU-HEP-19-03",
    doi = "10.1103/PhysRevD.103.014013",
    journal = "Phys. Rev. D",
    volume = "103",
    number = "1",
    pages = "014013",
    year = "2021"
}

@article{MSHT20,
    author = "Bailey, S. and Cridge, T. and Harland-Lang, L. A. and Martin, A. D. and Thorne, R. S.",
    title = "{Parton distributions from LHC, HERA, Tevatron and fixed target data: MSHT20 PDFs}",
    eprint = "2012.04684",
    archivePrefix = "arXiv",
    primaryClass = "hep-ph",
    reportNumber = "IPPP/20/58",
    doi = "10.1140/epjc/s10052-021-09057-0",
    journal = "Eur. Phys. J. C",
    volume = "81",
    number = "4",
    pages = "341",
    year = "2021"
}

@article{MSHT20aN3LO,
    author = "McGowan, J. and Cridge, T. and Harland-Lang, L. A. and Thorne, R. S.",
    title = "{Approximate N$^{3}$LO parton distribution functions with theoretical uncertainties: MSHT20aN$^3$LO PDFs}",
    eprint = "2207.04739",
    archivePrefix = "arXiv",
    primaryClass = "hep-ph",
    doi = "10.1140/epjc/s10052-023-11236-0",
    journal = "Eur. Phys. J. C",
    volume = "83",
    number = "3",
    pages = "185",
    year = "2023",
    note = "[Erratum: Eur.Phys.J.C 83, 302 (2023)]"
}

@article{NNPDF40,
  author = {Ball, R. D. and others},
  title = {The path to proton structure at 1\% accuracy},
  journal = {Eur. Phys. J. C},
  volume = {82},
  number = {5},
  pages = {428},
  year = {2022},
  doi = {10.1140/epjc/s10052-022-10328-7},
  eprint = {2109.02653},
  archivePrefix = {arXiv},
  primaryClass = {hep-ph}
}

@article{NNPDF40aN3LO,
    author = "Ball, Richard D. and others",
    collaboration = "NNPDF",
    title = "{The path to $\hbox {N}^3\hbox {LO}$ parton distributions}",
    eprint = "2402.18635",
    archivePrefix = "arXiv",
    primaryClass = "hep-ph",
    reportNumber = "Nikhef-2023-020, TIF-UNIMI-2023-23, Edinburgh 2023/29, CERN-TH-2024-033",
    doi = "10.1140/epjc/s10052-024-12891-7",
    journal = "Eur. Phys. J. C",
    volume = "84",
    number = "7",
    pages = "659",
    year = "2024"
}

@article{ABMP16,
    author = {Alekhin, S. and Bl{\"u}mlein, J. and Moch, S. and Placakyte, R.},
    title = "{Parton distribution functions, $\alpha_s$, and heavy-quark masses for LHC Run II}",
    eprint = "1701.05838",
    archivePrefix = "arXiv",
    primaryClass = "hep-ph",
    reportNumber = "DESY-16-179, DO-TH-16-13",
    doi = "10.1103/PhysRevD.96.014011",
    journal = "Phys. Rev. D",
    volume = "96",
    number = "1",
    pages = "014011",
    year = "2017"
}

@article{MMHT2014,
    author = "Harland-Lang, L. A. and Martin, A. D. and Motylinski, P. and Thorne, R. S.",
    title = "{Parton distributions in the LHC era: MMHT 2014 PDFs}",
    eprint = "1412.3989",
    archivePrefix = "arXiv",
    primaryClass = "hep-ph",
    reportNumber = "LCTS-2014-47, IPPP-14-97, DCPT-14-194",
    doi = "10.1140/epjc/s10052-015-3397-6",
    journal = "Eur. Phys. J. C",
    volume = "75",
    number = "5",
    pages = "204",
    year = "2015"
}

@article{Anastasiou:2005qj,
    author = "Anastasiou, Charalampos and Melnikov, Kirill and Petriello, Frank",
    title = "{Fully differential Higgs boson production and the di-photon signal through next-to-next-to-leading order}",
    eprint = "hep-ph/0501130",
    archivePrefix = "arXiv",
    reportNumber = "UH-511-1066-05",
    doi = "10.1016/j.nuclphysb.2005.06.036",
    journal = "Nucl. Phys. B",
    volume = "724",
    pages = "197--246",
    year = "2005"
}

@article{Buckley:2014ana,
      author         = "Buckley, Andy and Ferrando, James and Lloyd, Stephen and
                        Nordström, Karl and Page, Ben and Rüfenacht, Martin and
                        Schönherr, Marek and Watt, Graeme",
      title          = "{LHAPDF6: parton density access in the LHC precision
                        era}",
      journal        = "Eur. Phys. J.",
      volume         = "C75",
      year           = "2015",
      pages          = "132",
      doi            = "10.1140/epjc/s10052-015-3318-8",
      eprint         = "1412.7420",
      archivePrefix  = "arXiv",
      primaryClass   = "hep-ph",
      reportNumber   = "GLAS-PPE-2014-05, MCNET-14-29, IPPP-14-111, DCPT-14-222",
      SLACcitation   = "%%CITATION = ARXIV:1412.7420;%%"
}

@article{ParticleDataGroup:2020ssz,
    author = "Zyla, P. A. and others",
    collaboration = "Particle Data Group",
    title = "{Review of Particle Physics}",
    doi = "10.1093/ptep/ptaa104",
    journal = "PTEP",
    volume = "2020",
    number = "8",
    pages = "083C01",
    year = "2020"
}

@article{Chetyrkin:1997iv,
    author = "Chetyrkin, K. G. and Kniehl, Bernd A. and Steinhauser, M.",
    title = "{Hadronic Higgs decay to order $\alpha_s^4$}",
    eprint = "hep-ph/9705240",
    archivePrefix = "arXiv",
    reportNumber = "MPI-PHT-97-006",
    doi = "10.1103/PhysRevLett.79.353",
    journal = "Phys. Rev. Lett.",
    volume = "79",
    pages = "353--356",
    year = "1997"
}

@article{Anastasiou:2015vya,
    author = "Anastasiou, Charalampos and Duhr, Claude and Dulat, Falko and Herzog, Franz and Mistlberger, Bernhard",
    title = "{Higgs Boson Gluon-Fusion Production in QCD at Three Loops}",
    eprint = "1503.06056",
    archivePrefix = "arXiv",
    primaryClass = "hep-ph",
    reportNumber = "CERN-PH-TH-2015-055, CP3-15-07",
    doi = "10.1103/PhysRevLett.114.212001",
    journal = "Phys. Rev. Lett.",
    volume = "114",
    pages = "212001",
    year = "2015"
}

@article{Ahmed:2015qpa,
    author = "Ahmed, Taushif and Gehrmann, Thomas and Mathews, Prakash and Rana, Narayan and Ravindran, V.",
    title = "{Pseudo-scalar Form Factors at Three Loops in QCD}",
    eprint = "1510.01715",
    archivePrefix = "arXiv",
    primaryClass = "hep-ph",
    doi = "10.1007/JHEP11(2015)169",
    journal = "JHEP",
    volume = "11",
    pages = "169",
    year = "2015"
}

@article{Ahmed:2016otz,
      author         = "Ahmed, Taushif and Bonvini, Marco and Kumar, M. C. and
                        Mathews, Prakash and Rana, Narayan and Ravindran, V. and
                        Rottoli, Luca",
      title          = "{Pseudo-scalar Higgs boson production at N$^3$ LO$_{\text
                        {A}}$ +N$^3$ LL $'$}",
      journal        = "Eur. Phys. J.",
      volume         = "C76",
      year           = "2016",
      number         = "12",
      pages          = "663",
      doi            = "10.1140/epjc/s10052-016-4510-1",
      eprint         = "1606.00837",
      archivePrefix  = "arXiv",
      primaryClass   = "hep-ph",
      reportNumber   = "OUTP-16-13P",
      SLACcitation   = "%%CITATION = ARXIV:1606.00837;%%"
}

@article{Adler:1969gk,
    author = "Adler, Stephen L.",
    title = "{Axial vector vertex in spinor electrodynamics}",
    doi = "10.1103/PhysRev.177.2426",
    journal = "Phys. Rev.",
    volume = "177",
    pages = "2426--2438",
    year = "1969"
}

@article{Bhattacharya:2021hae,
    author = "Bhattacharya, Arunima and Kumar, M. C. and Mathews, Prakash and Ravindran, V.",
    title = "{Next-to-soft-virtual resummed prediction for pseudoscalar Higgs boson production at NNLO+$\overline{\rm NNLL}$}",
    eprint = "2112.02341",
    archivePrefix = "arXiv",
    primaryClass = "hep-ph",
    doi = "10.1103/PhysRevD.105.116015",
    journal = "Phys. Rev. D",
    volume = "105",
    number = "11",
    pages = "116015",
    year = "2022"
}

\end{document}